\documentclass[a4paper,12pt,openany,reqno]{article}

\usepackage{calc}
\usepackage[utf8]{inputenc}
\usepackage[T1]{fontenc}
\usepackage[french,english]{babel}

\usepackage{amsmath,amssymb,amsfonts,amsthm,latexsym}
\usepackage{mathrsfs,dsfont,cancel}

\usepackage{booktabs,graphicx,float}
\usepackage{pgf,tikz}
\usepackage{multicol,multirow}

\usepackage{newlfont}
\usepackage[all]{xy}
\usepackage{appendix}
\usepackage{frcursive}

\usepackage[authoryear]{natbib}

\usepackage[
    colorlinks=true,
    linkcolor=blue,
    citecolor=blue,
    urlcolor=blue
]{hyperref}

\newcommand{\orcidlink}[1]{%
\href{https://orcid.org/#1}{\textsuperscript{[ORCID]}}}

\usepackage{fancyhdr}
\newtheorem{theorem}{Theorem}[section]

\newtheorem{definition}{Definition}[section]
\newtheorem{remark}{Remark}[section]

\newenvironment{prov}[1][\underline{\textbf{Proof}}]{%
  \par\noindent\textbf{#1: }\itshape
}{\hfill$\square$\par}

\newcommand{\keywords}[1]{%
  \vspace{2ex}\noindent
  \textbf{Keywords: }#1\vspace{2ex}
}
\date{}

\begin{document}
%\maketitle
\title{E-Bayesian estimation of Gompertz distribution and its E-MSEs under several loss function in competing risks}
\author{
Thiery Donfack$^{*}$\,\orcidlink{0009-0002-8606-3717}\\
University of Maroua, Maroua\\
Cameroon \and
Georges Nguefack-Tsague$^{*}$\,\orcidlink{0000-0002-3847-3490}\\
University of Yaound\'e I, Yaound\'e\\
Cameroon \and
Didier Alain Njamen Njomen\,\orcidlink{0000-0002-4498-4019}\\
University of Maroua, Maroua\\
Cameroon \and
Fidel Djongreba Ndikwa\,\orcidlink{0000-0002-7313-2376}\\
University of Ebolowa, Ebolowa\\
Cameroon }

\begingroup
\renewcommand{\thefootnote}{}
\footnotetext{$^{*}$Corresponding authors:
\href{mailto:thierytd@yahoo.fr}{thierytd@yahoo.fr};
\href{mailto:nguefacktsague@gmail.com}{nguefacktsague@gmail.com}.}
\endgroup

\maketitle \abstract{Using a gamma prior distribution with a beta-distributed
shape hyperparameter and three alternative prior distributions for the rate
hyperparameter, each defined over a finite interval, we investigate the
Expected Mean Squared Error (E-MSE) and posterior risk estimation of a scale
parameter of the Gompertz distribution. The analysis is conducted using
progressively Type-I censored samples from a competing risks model with (K)
independent causes. We derive the posterior risk and E-MSE estimators under a
generalized quadratic loss function and establish that the resulting estimators
encompass those obtained under the quadratic, entropy, and DeGroot loss
functions as special cases.}


\section{Introduction and background}

Several estimations of the parameters of the Gompertz distribution in a
competitive risks context have been studied in the literature. The maximum
likelihood estimation has been studied by \citet{AL}, while the Bayesian
estimation and the hierarchical bayesian estimation have been investigated by
\citet{Als}, \citet{OJ} and \citet{NnD1}. All these methods involve integrals
whose computation is difficult and may require numerical methods.

The progress in computational mathematics and statistics during the past two
decades has contributed to the development of a new method called E-Bayesian
estimation introduced by \cite{HM4}. By considering the quadratic loss
function, \cite{HM4} proved by means of simulations, that the E-Bayesian
estimator is more efficient and easy to implement than the others. Since then,
there has been a growing interest in studying the E-Bayesian estimation. The
studies were implemented under different distributions such as the
%. The interest in such estimation is growing more and more. We note for this purpose the
exponential distribution \cite{WZW}, Pareto distribution \cite{BOF}, and
Gompertz distribution \cite{NnD1} . All these papers came to the same
conclusion that the E-Bayesian estimate is better than the Bayesian estimate.
\cite{MW} studied the E-Bayesian estimation of a parameter in the context of
competitive risks model under the quadratic and Linex loss functions. They also
concluded that the new method is more efficient under these loss functions.

In this paper, we assume that the survival time $X$ is a positive and
absolutely continuous random variable. Instead of observing independent and
identically distributed realizations (i.i.d) of duration $ X $, we observe the
realization of the variable $X$ subjected to various perturbations independent
or not of the phenomenon studied. In the presence of right-hand random
censorship, the lifetimes are not all observed. For some of them, one only
knows that they are greater than a certain known value.

There are several types of censorship: Type I, II, and III censorship. More information on the notion of censorship can be found on \cite{AP} or
\cite{FT}.
Type I censorship describes the situation where a test ends at a certain period
and one knows that the remaining individuals have not yet been observed. In
this case, the censorship time is fixed in advance and the number of
individuals not having been observed is a random variable. Let $C$ be a fixed
value, instead of observing the complete life time variables $X_1,\cdots,X_n$,
one observes $X_i$ when $X_i\leq C_i$ if not, one knows that $X_i > C_i$. We
use the following notation $T_i = X_i \wedge C_i = \min(X_i,C_i)$, with
$i=1,\cdots,n.$

In the case of simple type I censorship, all the individuals are censored after
the same length of time while in the case of progressive type I censorship
which is used in this article, all the individuals are censored at the same
date whatever the length of time they were followed. Gradually censored type I
data were first proposed by \cite{Als}. Indeed, in the context of this work,
progressively censored type I data is described as follows: assume that $ n $
units are wagered in a progressive life-test censorship scheme:
$(R_{1},R_{2},\ldots,R_{r})$, $1\leq r\leq n $. The experiment is over on the
date $\tau\in(0,\infty)$, $R_{i}\,\,\,(i=1,2, \ldots,r)$ and $r$ is fixed in
advance. At the time of the first failure $t_1$, $R_1$ of the remaining units
are randomly removed, at the time of the second failure $t_2$, $R_2$ of the
remaining units are randomly removed and so on. If the $r^{th}$ failure time
$t_r$ occurs before time $\tau$, all the remaining units $R_{r}=n-r
-(R_1+\ldots+R_{r-1})$ are removed and the terminal time of the experiment is
$t_r$. On the other hand, if the $r$th failure time $t_r$ does not occur before
time $\tau$ and only $J$ failures occur before time $\tau$, where $0\leq J\leq
r$, then at the time $\tau$, all the remaining $R_\tau^*=n-J -(R_1+\ldots+R_J)$
units are removed, and the terminal time of the experiment is $\tau$. We denote
the two cases as:
\begin{itemize}
    \item[] Case 1
$$t_{1}<t_{2}<\ldots<t_r,  \quad t_r<\tau;$$
    \item[] Case 2
$$t_{1}<t_{2}<\ldots<t_{J}<\tau<t_{J+1}<\ldots<t_r,\quad t_r>\tau.$$
\end{itemize}
In the reminder of this paper, we briefly present the notion of competitive
risks for the Gompertz modeling, and the E-Bayesian estimation of the scale
parameter of the Gompertz distribution under several loss functions.

\section{Competitive risks}
\subsection{Introduction}

In survival analysis, a competitive risks (or competing risks) situation occurs when the event of interest is subject to several causes. In this context, the event of interest has been modelled by various distributions such as Gompertz distribution (\cite{SM}, \cite{MW}), exponential distribution (\cite{MS}),
and Lindley distribution (\cite{JM1}).
%, stochastic process \cite{Nnj}. \\

In this paper, we adopt the same concepts as \cite{MW} and \cite{NnD}.
An examination of the literature has shown that for a given subject, at most
one event denoted by $\delta_k$ ($k\in\{1,\cdots, K\}$) among $ K $ events will
be observed. If no event occurs, then the subject is censored at the end of its
tracking ($\delta_{k} = 0$). In practice, one fixes a single event of interest
($\delta_{k} = 1 $) among the possible $ K $. We assumed that :
 \begin{itemize}
 \item[-] there are $ K $ competing independent failure modes;
 \item[-] the system failure only occurs in one of the competing $ K $ failure modes with durations $ T_{1}, \cdots, T_{K}$ ;
 \item[-] the system failure time is $T = \min\{T_{1}, \cdots, T_{K}\}$ which is a latent time;
 \item[-] the lifetime of the concurrent failure mode $k(k = 1, \cdots, K)$ denoted by $T_{k}$, follows a Gompertz distribution with parameters $\alpha_k$ and $\beta_k$: Gompertz($\alpha_{k},\beta_{k}$).
 \end{itemize}
 \subsection{Gompertz distribution in competitive risks}

\cite{HJ} used the Gompertz distribution of \cite{GB} to model the cumulative
incidence function (CIF) associated with an event. This CIF associated with an
event of type $k$ is denoted here by $F_{k}(t,\Psi_{k})$, defined by
\begin{eqnarray}
      F_{k}(t;\Psi_{k})=1-\exp\left\{-\frac{\beta_{k}}{\alpha_{k}}\left[\exp(\alpha_{k}t)-1\right]\right\},\label{eqa}
\end{eqnarray}
 with $ \Psi_{k}=(\alpha_{k};\beta_{k})\in \mathbb{R}^{*}\times
\mathbb{R}$. $\alpha_{k}$ is the shape parameter and $\beta_{k} $ the scale
parameter.
\medskip
\noindent The CIF is used in survival data for aging biology where $\alpha_{k}$
is the coefficient of the age-dependent mortality rate, and $\beta_{k}$
the coefficient of the death-age-independent rate (\cite{WM}).
These models are also widely used in demography where they make it possible to
estimate the lifespans of populations (\cite{BT}).
\begin{figure}[H]
\centering
\includegraphics[width=0.7\linewidth]{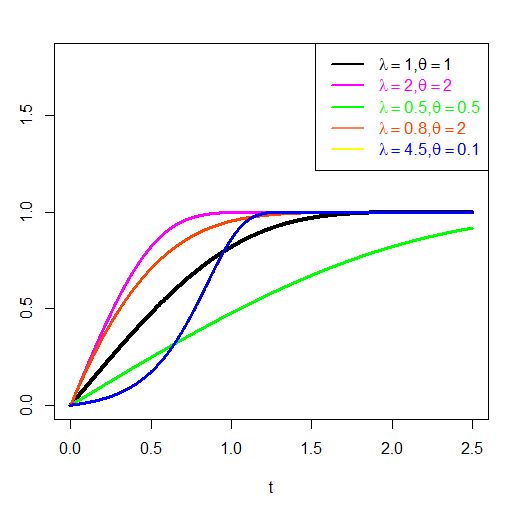}
\caption{Curve of the Gompertz distribution (pdf)}\label{fig1}
\end{figure}
 Figures 1 and 2 show the influence of the parameters $\alpha$ and $ \beta$ on the shape and behavior of the cumulative and density distribution function of the Gompertz distribution respectively.
\medskip
\noindent The associated density function $f_k$ is obtained by deriving the CIF
with respect to time. One has :
\begin{eqnarray}
f_{k}(t;\Psi_{k})= \frac{\partial F_{k}(t;\Psi_{k})}{\partial
t}=\beta_{k}\exp(\alpha_{k}t)\exp\left\{-\frac{\beta_{k}}{\alpha_{k}}\left[\exp(\alpha_{k}t)-1\right]\right\}.\label{eqb}
\end{eqnarray}

\begin{figure}[H]
\centering
\includegraphics[width=0.7\textwidth]{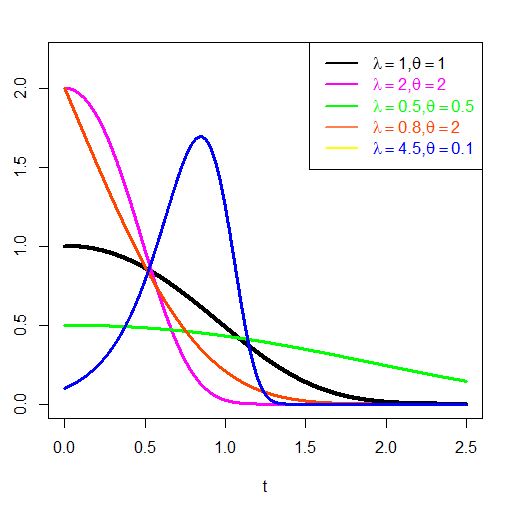}
\caption{Curve of the density function of the Gompertz distribution (pdf)}
\label{fig2}
\end{figure}

Under progressive type I censoring scheme, consider a population exposed to $K$
competitive risks. Let $k$ be a fixed constant such that
$$k\in\{1,2,\ldots,K\}$$.
$$\tau^{*} =\min\{t_r,\tau\}$$ and

\noindent \[R^{*} = \left\{ \begin{array}{ll}
r \qquad \textrm{if $ t_r \leq \tau $}\\
J \qquad \textrm{if $t_r>\tau$} \end{array}\right.\]

where\\ $\tau^{*}$ is the final time of the experiment, $R^{*}$ the number of
failures before time $\tau^{*}$. Unordered pairs $(t_{1},\,\,\alpha_{1}),\,\cdots,\,(t_{R^*},\,\,\alpha_{R^*})$ are the observed
failure data, where  $t_{1}, t_{2},\ldots,t_{R^*}$ are the failure times in
statistical order and $\alpha_{i}$ takes any integer in the set $\{1,\cdots,
K\}$.\\ Note that $\alpha_{i}= k\,\, (k=1,2,\ldots, K)$ indicates the failure
mode caused by the $ k$ th event.
\bigskip

\noindent Let \[\delta_{k}(\alpha_{i}) = \left\{ \begin{array}{ll}
1 \qquad \textrm{if $\alpha_{i}=k$}\\
0 \qquad \textrm{if $\alpha_{i}\neq k $} \end{array}\right.\] and $n_{k}=
\sum_{i=1}^{R^{*}}\delta_{k}(\alpha_{i}) \geq 0$ represents the total number of
failures due to the $k$ th event. Under the progressive type I censoring scheme
describes above, the likelihood function for $t=(t_1, t_2, \ldots, t_{R*})$ is
given by:
\begin{eqnarray}
L_{k}(t| \alpha_{k}, \beta_{k}) \propto \prod_{k=1}^{K}\left[
\prod_{i=1}^{R^{*}}f_{k}(t_{i})^{\delta_{k}(\alpha_{i})}[1-F_{k}(t_{i})]^{1-
\delta_{k}(\alpha_{i})}  [1-F_{k}(t_{i})]^{R_{i}} [1-F_{k}(\tau^{*})]^{n-R^{*}-
\sum_{i=1}^{R^{*}}R_{i}} \right]\label{eqlv}
\end{eqnarray}
where $R_{i}$ is the $i$th remainder in the random variables. \\
After calculation (\cite{NnD}), the maximum likelihood function is given
by:
\begin{eqnarray}
L_{k}(t| \alpha_{k}, \beta_{k})&=& \prod_{k=1}^{K}\left[\beta_{k}^{n_{k}} \exp
\left\lbrace \alpha_{k} \sum_{i=1}^{R^{*}}\delta_{k}(\alpha_{i})t_{i}
-\left(\frac{\beta_{k}}{\alpha_{k}}\right)\times A_{k}\right\rbrace \right]
\end{eqnarray}
with
$$A_{k}=\sum_{i=1}^{R^{*}}\left(R_{i}+1\right)\left(e^{\alpha_{k}t_{i}}-1\right)+
\left(n-R^{*}-\sum_{i=1}^{R^{*}}R_{i}\right)\left(e^{\alpha_{k}r^{*}}-1\right)
\qquad \mathrm{and}\qquad \alpha_{k}>0. \qquad(*)$$
In addition to the distribution of \cite{GB}, we consider the gamma
distribution with parameters $a$ and $b$,  whose density function $\pi$ is
defined for all $x \in \mathbb R$ by:
\begin{equation}\label{}
 \pi(x;a,b) = \frac{b^a}{\Gamma(k)}x^{a-1} \exp({-bx}) \mathbb I(x>0),
\end{equation}
where $\Gamma$ is the Gamma function defined for all $a>0$ by :
\begin{equation}\label{}
\Gamma(a)=\int_{0}^{\infty}e^{-x}x^{a-1}dx.
\end{equation}
It is easy to check that for all $a>0$, $\Gamma(a+1)=a\Gamma(a),$ and in
particular for $a$ integer, $\Gamma(a)=(a-1)!$. By convention,
$\Gamma(\frac{1}{2})=\sqrt{\pi}$.
\medskip

\noindent We also consider the Beta density function of parameters $u>0$ and
$v>0$,  defined for $x \in \mathbb R$ by:
$${x^{u-1}(1-x)^{v-1} \over B(u,v)} \mathbb I(0\le x \le 1),$$
where for $u>0$ and $v>0$,
$$B(u,v)=\int_{0}^{1}t^{u-1}(1-t)^{v-1}dt.$$

\noindent One easily shows that for all $x>0$ and $y>0,$
\begin{eqnarray}
B(x,y+1)=\frac{y}{x+y}B(x,y).\label{eq}
\end{eqnarray}
and
\begin{equation*}
%\label{}
B(x,y) = \frac{\Gamma(x)\Gamma(y)}{\Gamma(x,y)}=B(y,x).
\end{equation*}
\noindent The Polygamma function of oder m is a meromorphic function on the complex numbers $\mathds{C}$ defined as the
(m+1)th derivative of the logarithm of the gamma function:
\begin{eqnarray}
\psi^{(m)}(z)=\left(\frac{d}{dz}\right)^{m}\psi(z)=\left(\frac{d}{dx}\right)^{m+1}log\Gamma(z).
\end{eqnarray}
Thus
\begin{eqnarray}
\psi^{(0)}(z)=\psi(z)= \frac{\Gamma^{\prime}(z)}{\Gamma(z)}.
\end{eqnarray}
 holds where $\Gamma^{\prime}(z)=\int_{0}^{\infty}ln(y) y^{z-1}  e^{-y}dy$ is the digamma function and $\Gamma(z)=\int_{0}^{\infty}y^{z-1}e^{-y}dy$
is the gamma function.\\
Then
\begin{eqnarray}
\psi(z)=\frac{\int_{0}^{\infty}ln(y) y^{z-1}
e^{-y}dy}{\int_{0}^{\infty}y^{z-1}e^{-y}dy}.
\end{eqnarray}
With $ \psi(1)=-\gamma=0,577$ where $\gamma$ is the euler-Mascheroni constant.

\subsection{E-Bayesian and E-MSE}

Bayesian methods in the context of competing risks are studied for instance by
\cite{HM}, \cite{HM3}, \cite{MW}, and \cite{HFY}. The E-Bayesian estimation is a
new method for estimating the probability of failure in the case of two
hyperparameters. Introduced by \cite{HM}, \cite{HM3}, and \cite{HM4} in the context
of a single risk, it is based on the calculation of the posterior mean of the
Bayes estimators.
% using three different prior distributions.  This was done in the context of a single risk.
\medskip

\noindent Here we consider the E-Bayesian estimation of the shape parameter
$\lambda$ of the Gompertz distribution in a competing risks context. Under the
entropy loss function, we assume $\lambda$ follows a Gamma prior distribution
$\pi(\lambda|a,b)$ where $ a> 0$ and $ b>0$ are the hyperparameters \cite{NnD1}
.

\begin{definition} ($\mathrm{\textbf{\cite{HM}}}$)
We assume $\widehat{\lambda}_{B}$ is the Bayesian estimator of $\lambda$, and
$\pi(\lambda|a,b)$  is a priori density having the hyperparameters $a$ and $b$.
Then the E-Bayesian estimate of $\lambda$ is given by :
\begin{eqnarray}
\widehat{\lambda}_{EB}=\int\int_{\mathcal{D}}\widehat{\lambda}_{B}\pi(\lambda|(a,b)dadb=E_{\pi}[\widehat{\lambda}_{B}(a,b)],
\end{eqnarray}
where $\mathcal{D}$ is the domain which of space of parameters $a$ and $b$.
\end{definition}

\begin{definition} ($\mathrm{\textbf{\cite{HM}}}$)
An E-Bayesian estimate of $\lambda$ is the expectation of
$E_{\pi}[\widehat{\lambda}_{B}(a,b)]$ computed with respect to any joint
distribution $\pi(a,b)$ of $a$ and $b$.
\end{definition}

\begin{definition} ($\mathrm{\textbf{\cite{HM5}}}$)
Although mean square error (MSE) serves as a standard metric for estimation error, analytical characterization of estimation error in E-Bayesian estimation has received limited attention given the novelty of the method. Accordingly, the expected mean square error (E-MSE) has been formulated for models with both two hyperparameters and a single hyperparameter. From which we get the MSE of Bayesian estimation of $\widehat{\lambda}_{B}(a,b)$ as

\begin{eqnarray}
MSE[\widehat{\lambda}_{B}(a,b)]&=&
E\{[{\lambda}-\widehat{\lambda}_{B}(a,b)]^{2}|t\}\label{eqla}.
\end{eqnarray}

So we can fix the E-Bayesian estimation of MSE called E-MSE as follows:

\begin{eqnarray}
E-MSE[\widehat{\lambda}_{EB}(a,b)]=\int \int_{D}
MSE[\widehat{\lambda}_{B}(a,b)]\pi(a,b)d a d b\label{eqlb},
\end{eqnarray}
which is the E-MSE (Expected Mean Square Error) of E-Bayesian estimation
$\widehat{\lambda}_{EB}(a,b)$ where $\mathcal{D}$ is the domain  of parameters
$a$ and $b$, $\pi(a,b)$ is a priori density having the hyperparameters $a$ and
$b$ over $\mathcal{D}$; $E-MSE[\widehat{\lambda}_{EB}(a,b)]=E\left\{MSE[\widehat{\lambda}_{B}(a,b)]\right\}.$
\end{definition}

In the context of competitive risks, \cite{OHM} considered the Bayesian
estimation of the parameter $\beta_{k}$ and assumed that $\beta_{k}$ follows an
a priori Gamma distribution $\pi(\beta_{k}|a_{k},b_{k})$, with hyperparameters
$ a_ {k}> 0 $ and $ b_ {k}> 0 $. These must be selected to guarantee that
$\pi(\beta_{k})$ be a decreasing function of $\beta_{k}$. For this reason, they
must be choosen such that
$$\frac{\partial\pi(\beta_{k}|a_k,b_k)}{\partial\beta_{k}}<0.$$ Since
\begin{eqnarray}
\frac{\partial\pi(\beta_{k}|a_k,b_k)}{\partial\beta_{k}}=\frac{b_{k}^{a_{k}}}{\Gamma
(a_{k})}\left(a_{k}-1-b_{k}\beta_{k}\right)\beta_{k}^{a_{k}-2}\exp(-b_{k}\beta_{k}),
\label{eq k}
\end{eqnarray}
from $(\ref{eq k})$, $a_k$ and $b_k$ must achieve $ 0<a_{k}<1$  and $b_{k}>0.$
\medskip

\noindent We assume subsequently that $a_{k}$ and $b_{k}$ are independent
random variables, with joint (a priori) distribution of the form
$\widetilde{\pi}(a_{k},b_{k})=\widetilde{\pi}(a_{k})\widetilde{\pi}(b_{k}),$
where $\widetilde{\pi}$ is a density function. In the sequel, we use three
different priori distributions for $a_k$ and $b_k$ as defined by \cite{OHM}.
The influence of each of these  E-Bayesian estimation of $\beta_k$ is
investigated. The three a-priori joint distributions of $a_k$ and $b_k$ are
defined by :
\begin{eqnarray}
\left\{\begin{array}{r@{~}c@{~}l}
\widetilde{\pi_{1}}(a_{k},b_{k})&=&\frac{1}{c_{k}B(u_{k},v_{k})}a_{k}^{u_{k}-1}(1-a_{k})^{v_{k}-1}\\[0.25cm]
\widetilde{\pi_{2}}(a_{k},b_{k})&=&\frac{2}{c_{k}^{2}B(u_{k},v_{k})}(c_{k}-b_{k})a_{k}^{u_{k}-1}(1-a_{k})^{v_{k}-1}\\[0.25cm]
\widetilde{\pi_{3}}(a_{k},b_{k})&=&\frac{2b_{k}}{c_{k}^{2}B(u_{k},v_{k})}a_{k}^{u_{k}-1}(1-a_{k})^{v_{k}-1},
\end{array}\right.
\label{systr}
\end{eqnarray}
where $a_{k}$ and $b_{k}$ are such that
\begin{equation*}
%\label{systs}
    0<a_{k}<1,~~ 0<b_{k}<c_{k},~~c_k>0.
\end{equation*}

\section{E-MSE and posterior risk estimation under the generalized quadratic loss function}

\subsection{Generalized quadratic loss function}
The quadratic loss function proposed by  \cite{Als}  and \cite{G} is defined by
: $$ L(\theta, d)=(\theta-d)^2,$$ where $\theta\in\Theta$ the parameters space,
$d\in \mathcal{D}$ the decision space.

A variant of this loss function is the weighted squared loss function of the
form $$ L(\theta, d) = \omega(\theta)(\theta - d)^2,$$ where $\omega$ is a
weight function.

A cost function is any real-valued function $L$ defined on $\Theta\times
\mathcal{D}$.
In general, a loss function is a measurable positive function defined on
$(\Theta\times \mathcal{D})$.

The parameters space $\Theta$ is endowed with a probability $\pi$ such that
$(\Theta,\mathcal{A},\pi)$ is a probabilized space. We write $\theta\sim\pi$ to
mean that $\theta$ has distribution $\pi$ called a-priori law. The prior distribution encapsulates both prior knowledge and epistemic uncertainty regarding the event of interest before data are observed.

Under the assumption of a quadratic cost, the Bayes estimator $\delta^{\pi}(x)$
of $\theta$ associated with the prior distribution $\pi$ is the posterior mean
of $\theta$ defined by:
$$\delta^{\pi}(x)=E_{\pi}(\cdot|x)(\theta)=
\int_{\theta\in\Theta}L(\theta,\delta(x))\pi(\theta|x)d\theta.$$

The E-Bayesian estimator of $\beta_k$ with hyperparameters $a_k$ and $b_k$ is
given by:
$$
\widehat{\beta_{k}}_{(EBQG_i)}=\int\int_{\mathcal{D}}\widehat{\beta_{k}}_{(BQG)}(a_{k},b_{k})\pi_{i}(a_{k},b_{k})db_{k}da_{k},\quad
i=1,2,3,$$ where $\mathcal{D}$ is the decision space, and
$\widehat{\beta}_{k(BQG)}$ is the Bayesian estimator of $\beta_{k}$ defined in
Theorem 4.1 of \cite{NnD} and recalled below :
\begin{eqnarray}
\widehat{\beta}_{k(BQG)}(\alpha_k,\beta_k)=\frac{n_{k}+a_{k}+\alpha-1}{b_{k}+\frac{A_{k}}{\alpha_{k}}},\quad
\mathrm{with}\,\,\, \alpha_k>0.\label{eqla11}
\end{eqnarray}
A priori distribution defined above will allow us in the following subsection
to determine the estimators of the Bayesian expectation for the different loss
functions considered.

\subsection{MSE of $\widehat{\beta_{k}}(a_{k},b_{k})$ under the generalized quadratic loss function}

The MSE of Bayesian estimation $\widehat{\beta_{k}}(a_{k},b_{k})$ under the
generalized quadratic loss function, can be obtained from $(\ref{eqla11})$ and
$(\ref{eqla})$ as follows:
\begin{eqnarray}
MSE[\widehat{\beta}_{k(BQG)}(a_{k},b_{k})]&=&E\{[{\beta}_{k}-\widehat{\beta}_{k(BQG)}(a_{k},b_{k})]^{2}|t\}\label{eqla1}.
\end{eqnarray}
Then the MSE of $\widehat{\beta_{k}}(a_{k},b_{k})$ is given by:
\begin{eqnarray}
MSE\left[\widehat{\beta}_{k(BQG)}(a_{k},b_{k})|t\right]&=&
\frac{n_{k}+a_{k}+\alpha^{2}-2\alpha+1}{(b_{k}+ \frac{A_{k}}{\alpha_{k}})^{2}}
 \qquad avec \quad \alpha_{k}>0.
\end{eqnarray}

\begin{prov}
 Under the generalized quadratic loss function, the MSE is given by:
\begin{eqnarray*}
MSE\left[\widehat{\beta}_{k(BQG)}(a_{k},b_{k})|t\right]
&=& E\left\{[\beta_{k}-\widehat{\beta}_{k(BQG)}(a_{k},b_{k})|t]^{2}\right\}\\
&=&E(\beta^{2}_{k}|t)-2E(\beta_{k}|t)\widehat{\beta}_{k(BQG)}(a_{k},b_{k})
+[\widehat{\beta}_{k(BQG)}(a_{k},b_{k})]^{2}.
\end{eqnarray*}

\begin{eqnarray*}
E(\beta_{k}|t)&=&\int_{0}^{\infty}\beta_{k}\pi(\beta_{k}|t)d\beta_{k}\\
&=&\int_{0}^{\infty}\frac{\beta_{k}^{n_{k}+a_{k}}}{\Gamma(n_{k}+a_{k})}\left(b_{k}+\frac{A_{k}}{\alpha_{k}} \right)^{n_{k}+a_{k}} \exp \left\lbrace - \beta_{k}(b_{k}+\frac{A_{k}}{\alpha_{k}})\right\rbrace d\beta_{k}\\
&=&\frac{\left(b_{k}+\frac{A_{k}}{\alpha_{k}} \right)^{n_{k}+a_{k}}}{\Gamma(n_{k}+a_{k})} \int_{0}^{\infty} \beta_{k}^{n_{k}+a_{k}} \exp \left\lbrace - \beta_{k}(b_{k}+\frac{A_{k}}{\alpha_{k}})\right\rbrace d\beta_{k} \qquad \\
&=& L \int_{0}^{\infty} \beta_{k}^{n_{k}+a_{k}} \exp \left\lbrace -
\beta_{k}(b_{k}+ \frac{A_{k}}{\alpha_{k}})\right\rbrace d\beta_{k} \quad with
\quad L =\frac{\left(b_{k}+\frac{A_{k}}{\alpha_{k}}
\right)^{n_{k}+a_{k}}}{\Gamma(n_{k}+a_{k})}\\
&=& L \int_{0}^{\infty} \beta_{k}^{n_{k}+a_{k}} \left( \frac{b_{k}+
\frac{A_{k}}{\alpha_{k}}}{b_{k}+\frac{A_{k}}{\alpha_{k}}} \right)^{n_{k}+a_{k}}
\exp \left\lbrace -
\beta_{k}(b_{k}+\frac{A_{k}}{\alpha_{k}})\right\rbrace d\beta_{k}\\
&=&\frac{L}{\left(b_{k}+\frac{A_{k}}{\alpha_{k}} \right)^{n_{k}+a_{k}}} \int_{0}^{\infty} \left[\left(b_{k}+ \frac{A_{k}}{\alpha_{k}} \right)\beta_{k}\right]^{n_{k}+a_{k}} \exp \left\lbrace - \beta_{k}(b_{k}+ \frac{A_{k}}{\alpha_{k}})\right\rbrace d\beta_{k}\\
&=& \frac{L}{\left(b_{k}+ \frac{A_{k}}{\alpha_{k}}\right)^{n_{k}+a_{k}+1}}
\times \Gamma(n_{k}+a_{k}+1)\\
&=&\frac{n_{k}+a_{k}}{b_{k}+ \frac{A_{k}}{\alpha_{k}}}.
\end{eqnarray*}

So $$ E(\beta_{k}|t)=\frac{n_{k}+a_{k}}{b_{k}+ \frac{A_{k}}{\alpha_{k}}}.$$

Likewise,
\begin{eqnarray*}
E(\beta^{2}_{k}|t)&=& \int_{0}^{\infty}\beta_{k}^{2}\pi(\beta_{k}|t)d\beta_{k}\\
&=& \int_{0}^{\infty} \beta_{k}^{2}\pi(\beta_{k}|t)d\beta_{k}\\
&=&
\int_{0}^{\infty} \beta_{k}^{n_{k}+a_{k}+1} \times L \times \exp \left\lbrace - \beta_{k}(b_{k}+ \frac{A_{k}}{\alpha_{k}})\right\rbrace d\beta_{k}\\
&=&
L \int_{0}^{\infty} \beta_{k}^{n_{k}+a_{k}+1} \times \exp \left\lbrace - \beta_{k}(b_{k}+\frac{A_{k}}{\alpha_{k}})\right\rbrace d\beta_{k}\\
&=&
L \int_{0}^{\infty} \frac{\left[\left(b_{k}+ \frac{A_{k}}{\alpha_{k}} \right)\beta_{k}\right]^{n_{k}+a_{k}+1}}{\left(b_{k}+ \frac{A_{k}}{\alpha_{k}} \right)^{n_{k}+a_{k}+1}} \times \exp \left\lbrace - \beta_{k}(b_{k}+\frac{A_{k}}{\alpha_{k}})\right\rbrace d\beta_{k}\\
&=&
\frac{L}{\left(b_{k}+\frac{A_{k}}{\alpha_{k}} \right)^{n_{k}+a_{k}+1}} \int_{0}^{\infty} \left[\left(b_{k}+\frac{A_{k}}{\alpha_{k}} \right)\beta_{k}\right]^{n_{k}+a_{k}+1} \times \exp \left\lbrace - \beta_{k}(b_{k}+\frac{A_{k}}{\alpha_{k}})\right\rbrace d\beta_{k}\\
&=& \frac{L}{\left(b_{k}+ \frac{A_{k}}{\alpha_{k}} \right)^{n_{k}+a_{k}+2}}
\times \Gamma(n_{k}+a_{k}+2)\\
&=&\frac{(n_{k}+a_{k}+1)(n_{k}+a_{k})}{\left(b_{k}+ \frac{A_{k}}{\alpha_{k}}
\right)^{2}}.
\end{eqnarray*}

So
 $$ E(\beta^{2}_{k}|t)=\frac{(n_{k}+a_{k}+1)(n_{k}+a_{k})}{\left(b_{k}+
\frac{A_{k}}{\alpha_{k}} \right)^{2}}.$$ \label{E2}

 Thus
\begin{eqnarray*}
MSE\left\{\left[\widehat{\beta}_{k(BQG)}(a_{k},b_{k})|t\right]^{2}\right\}
&=&E(\beta^{2}_{k}|t)-2E(\beta_{k}|t)\widehat{\beta}_{k(BQG)}(a_{k},b_{k})
+[\widehat{\beta}_{k(BQG)}(a_{k},b_{k})]^{2}
\end{eqnarray*}
\begin{eqnarray*}
&=&\frac{(n_{k}+a_{k}+1)(n_{k}+a_{k})}{\left(b_{k}+ \frac{A_{k}}{\alpha_{k}}
\right)^{2}}-2\left(\frac{n_{k}+a_{k}+\alpha-1}{b_{k}+
\frac{A_{k}}{\alpha_{k}}}\right)\left(\frac{n_{k}+a_{k}}{b_{k}+
\frac{A_{k}}{\alpha_{k}}}\right)+\left(\frac{n_{k}+a_{k}+\alpha-1}{b_{k}+
\frac{A_{k}}{\alpha_{k}}}\right)^{2}\\
&=&\frac{(n_{k}+a_{k}+1)(n_{k}+a_{k})}{\left(b_{k}+ \frac{A_{k}}{\alpha_{k}}
\right)^{2}}+\frac{(n_{k}+a_{k}+\alpha-1)\left[\alpha-(n_{k}+a_{k}+1)\right]}{\left(b_{k}+
\frac{A_{k}}{\alpha_{k}}\right)^{2}}\\
&=&\frac{n_{k}+a_{k}+\alpha^{2}-2\alpha+1}{\left(b_{k}+
\frac{A_{k}}{\alpha_{k}}\right)^{2}}.
\end{eqnarray*}
Then
\begin{eqnarray}
MSE\left[\widehat{\beta}_{k(BQG)}(a_{k},b_{k})|t\right]&=&\frac{n_{k}+a_{k}+\alpha^{2}-2\alpha+1}{\left(b_{k}+
\frac{A_{k}}{\alpha_{k}}\right)^{2}}\qquad with \quad \alpha_{k}>0.
\end{eqnarray}
\end{prov}

\subsection{Posterior risk of $\widehat{\beta_{k}}$ under the quadratic loss function}

The posterior risk of $\widehat{\beta_{k}}$  is denoted
$PR(\widehat{\beta}_{k(BQ)})$. It was defined under the quadratic loss function
by \cite{AM1} as:
\begin{eqnarray}
PR(\widehat{\beta_{k}}_{(BQ)})
&=&1-\frac{\left[E(\beta_{k}^{-1}|t)\right]^{2}}{\left[E(\beta_{k}^{-2}|t)\right]}.
\end{eqnarray}
\begin{theorem}
Under the quadratic loss function, the posterior risk of $\widehat{\beta_{k}}$
for the Gompertz distribution are given by :
\begin{eqnarray*}
PR(\widehat{\beta_{k}}_{(BQ)}) &=&\frac{1}{n_{k}+a_{k}-1}.
\end{eqnarray*}
\end{theorem}

\begin{prov}
Under the quadratic loss function, the posterior risk of $\widehat{\beta_{k}}$
is:
\begin{eqnarray*}
PR(\widehat{\beta_{k}}_{(BQ)})
&=&1-\frac{\left[E((\beta_{k}^{-1})|t)\right]^{2}}{\left[E(\beta_{k}^{-2}|t)\right]}\\
&=&1-\left(\frac{b_{k}+\frac{A_{k}}{\alpha_{k}}}{n_{k}+a_{k}-1}\right)^{2}\times\frac{(n_{k}+a_{k}-1)(n_{k}+a_{k}-2)}{\left(b_{k}+\frac{A_{k}}{\alpha_{k}}\right)^{2}}\\
&=&1-\frac{n_{k}+a_{k}-2}{n_{k}+a_{k}-1}\\
&=&\frac{1}{n_{k}+a_{k}-1}.
\end{eqnarray*}
Then
\begin{eqnarray*}
PR(\widehat{\beta_{k}}_{(BQ)}) &=&\frac{1}{n_{k}+a_{k}-1}.
\end{eqnarray*}
\end{prov}

\subsection{E-MSE of $\widehat{\beta_{k}}$ under the generalized quadratic loss function}

\begin{theorem}
Under the generalized quadratic loss function, the E-MSEs of
$\widehat{\beta_{k}}$ obtained with the priors $\pi_i(a_{k}, b_{k})$, $i\in\{1,
2, 3\}$ are given respectively by:
\begin{eqnarray}
\left\{\begin{array}{r@{~}c@{~}l}
E-MSE\left(\widehat{\beta_{k}}_{(EBQG1)}\right)&=& \displaystyle \frac{\left[n_{k}+\alpha^{2}-2\alpha+1+\frac{u_{k}}{u_{k}+v_{k}}\right]}{\frac{A_{k}}{\alpha_{k}}\left(c_{k}+\frac{A_{k}}{\alpha_{k}}\right)}\\[0.25cm]
E-MSE\left(\widehat{\beta_{k}}_{(EBQG2)}\right)&=& \displaystyle
2c_{k}^{-2}\left[\frac{c_{k}}{\frac{A_{k}}{\alpha_{k}}}-\ln\left(1+\frac{c_{k}}{\frac{A_{k}}{\alpha_{k}}}
\right)\right]\left[n_{k}+\alpha^{2}-2\alpha+1+\frac{u_{k}}{u_{k}+v_{k}}\right]\\[0.25cm]
E-MSE\left(\widehat{\beta_{k}}_{(EBQG3)}\right)&=& \displaystyle
2c_{k}^{-2}\left[-\frac{c_{k}}{\frac{A_{k}}{\alpha_{k}}}+\ln\left(1+\frac{c_{k}}{\frac{A_{k}}{\alpha_{k}}}
\right)\right]\left[n_{k}+\alpha^{2}-2\alpha+1+\frac{u_{k}}{u_{k}+v_{k}}\right]
\end{array}\right.\label{systr1}
\end{eqnarray}
With $\alpha_{k}>0,\,\,\, 0<a_k<1\,\,\,and \,\,\,0<b_k<c_k.$
\end{theorem}

\begin{prov}
For $i=1$, we have, for the generalized quadratic loss function, and the prior
$\pi_{1}(a_{k}, b_{k}),$ the E-MSE of $\widehat{\beta_{k}}$ given by:
%
%Thus,
\begin{eqnarray*}
E-MSE\left(\widehat{\beta_{k}}_{(EBQG1)}\right)&=&\int_{0}^{1}\int_{0}^{c_{k}}MSE\left(\widehat{\beta_{k}}_{(BQG)}\right)\pi_{1}(a_{k},b_{k})db_{k}da_{k}
\end{eqnarray*}
\begin{eqnarray*}
&=&\int_{0}^{1}\int_{0}^{c_{k}}\frac{n_{k}+a_{k}+\alpha^{2}-2\alpha+1}{(b_{k}+
\frac{A_{k}}{\alpha_{k}})^{2}}\times\frac{1}{c_{k}B(u_{k},v_{k})}\times a_{k}^{u_{k}-1}(1-a_{k})^{v_{k}-1}db_{k}da_{k};\\
&=&\int_{0}^{1}\frac{1}{c_{k}B(u_{k},v_{k})}\times
a_{k}^{u_{k}-1}(1-a_{k})^{v_{k}-1}\times\left(\int_{0}^{c_{k}}\frac{n_{k}+a_{k}+\alpha^{2}-2\alpha+1}{(b_{k}+
\frac{A_{k}}{\alpha_{k}})^{2}}db_{k}\right)da_{k};\\
&=&\int_{0}^{1}\frac{n_{k}+a_{k}+\alpha^{2}-2\alpha+1}{c_{k}B(u_{k},v_{k})}\times
a_{k}^{u_{k}-1}(1-a_{k})^{v_{k}-1}\times\left(\int_{0}^{c_{k}}\frac{1}{(b_{k}+
\frac{A_{k}}{\alpha_{k}})^{2}}db_{k}\right)da_{k};\\
&=&\int_{0}^{1}\frac{n_{k}+a_{k}+\alpha^{2}-2\alpha+1}{c_{k}B(u_{k},v_{k})}\times
a_{k}^{u_{k}-1}(1-a_{k})^{v_{k}-1}\times\left[\frac{-1}{b_{k}+
\frac{A_{k}}{\alpha_{k}}}\right]^{c_{k}}_{0}da_{k};\\
&=&\frac{1}{c_{k}B(u_{k},v_{k})}\times\frac{c_{k}}{\frac{A_{k}}{\alpha_{k}}\left(c_{k}+\frac{A_{k}}{\alpha_{k}}\right)}\int_{0}^{1}\left[n_{k}+a_{k}+\alpha^{2}-2\alpha+1\right]\times
a_{k}^{u_{k}-1}(1-a_{k})^{v_{k}-1}da_{k};\\
&=&\frac{1}{c_{k}B(u_{k},v_{k})}\times\frac{c_{k}}{\frac{A_{k}}{\alpha_{k}}\left(c_{k}+\frac{A_{k}}{\alpha_{k}}\right)}\times I\\
&=&\frac{1}{c_{k}B(u_{k},v_{k})}\times\frac{c_{k}}{\frac{A_{k}}{\alpha_{k}}\left(c_{k}+\frac{A_{k}}{\alpha_{k}}\right)}\times \left[n_{k}+\alpha^{2}-2\alpha+1\right]B(u_{k},v_{k})+\frac{u_{k}}{u_{k}+v_{k}}B(u_{k},v_{k});\\
&=&\frac{1}{c_{k}B(u_{k},v_{k})}\times\frac{c_{k}}{\frac{A_{k}}{\alpha_{k}}\left(c_{k}+\frac{A_{k}}{\alpha_{k}}\right)}\times
B(u_{k},v_{k})\left[n_{k}+\alpha^{2}-2\alpha+1+\frac{u_{k}}{u_{k}+v_{k}}\right].
\end{eqnarray*}
 Then
\begin{eqnarray}
 E-MSE\left(\widehat{\beta_{k}}_{(EBQG1)}\right)&=&\frac{\left[n_{k}+\alpha^{2}-2\alpha+1+\frac{u_{k}}{u_{k}+v_{k}}\right]}{\frac{A_{k}}{\alpha_{k}}\left(c_{k}+\frac{A_{k}}{\alpha_{k}}\right)}.\label{eqq3}
 \end{eqnarray}

For $i=2,$ we have for the generalized quadratic loss function, and for the
prior $\pi_{2}(a_{k}, b_{k})$, the
 E-MSE of $\widehat{\beta_{k}}$ given by:
\begin{eqnarray*}
E-MSE\left(\widehat{\beta_{k}}_{(EBQG2)}\right)&=&\int_{0}^{1}\int_{0}^{c_{k}}MSE\left(\widehat{\beta_{k}}_{(BQG)}\right)\pi_{2}(a_{k},b_{k})db_{k}da_{k}
\end{eqnarray*}
\begin{eqnarray*}
&=&\int_{0}^{1}\int_{0}^{c_{k}}\frac{n_{k}+a_{k}+\alpha^{2}-2\alpha+1}{(b_{k}+
\frac{A_{k}}{\alpha_{k}})^{2}}\times\frac{2}{c_{k}^{2}B(u_{k},v_{k})}(c_{k}-b_{k})\times a_{k}^{u_{k}-1}(1-a_{k})^{v_{k}-1}db_{k}da_{k};\\
&=&\int_{0}^{1}\frac{2(n_{k}+a_{k}+\alpha^{2}-2\alpha+1)}{c_{k}^{2}B(u_{k},v_{k})}\times
a_{k}^{u_{k}-1}(1-a_{k})^{v_{k}-1}\left(\int_{0}^{c_{k}}\frac{c_{k}-b_{k}}{(b_{k}+
\frac{A_{k}}{\alpha_{k}})^{2}}db_{k}\right)da_{k};\\
&=&\int_{0}^{1}\frac{2(n_{k}+a_{k}+\alpha^{2}-2\alpha+1)}{c_{k}^{2}B(u_{k},v_{k})}\times
a_{k}^{u_{k}-1}(1-a_{k})^{v_{k}-1}\left[\frac{-\left(c_{k}+\frac{A_{k}}{\alpha_{k}}\right)}{b_{k}+\frac{A_{k}}{\alpha_{k}}}-\ln\left(b_{k}+\frac{A_{k}}{\alpha_{k}}\right)\right]^{c_{k}}_{0}da_{k};\\
&=&\frac{2}{c_{k}^{2}B(u_{k},v_{k})}\left[\frac{c_{k}}{\frac{A_{k}}{\alpha_{k}}}-\ln\left(1+\frac{c_{k}}{\frac{A_{k}}{\alpha_{k}}}
\right)\right]\int_{0}^{1}\left[(n_{k}+\alpha^{2}-2\alpha+1)+a_{k}\right]\times
a_{k}^{u_{k}-1}(1-a_{k})^{v_{k}-1}da_{k};\\
&=&\frac{2}{c_{k}^{2}B(u_{k},v_{k})}\left[\frac{c_{k}}{\frac{A_{k}}{\alpha_{k}}}-\ln\left(1+\frac{c_{k}}{\frac{A_{k}}{\alpha_{k}}}
\right)\right]\times
B(u_{k},v_{k})\left[n_{k}+\alpha^{2}-2\alpha+1+\frac{u_{k}}{u_{k}+v_{k}}\right]\\
&=&\frac{2}{c_{k}^{2}}\left[\frac{c_{k}}{\frac{A_{k}}{\alpha_{k}}}-\ln\left(1+\frac{c_{k}}{\frac{A_{k}}{\alpha_{k}}}
\right)\right]\left[n_{k}+\alpha^{2}-2\alpha+1+\frac{u_{k}}{u_{k}+v_{k}}.\right]
\end{eqnarray*}
Then
\begin{eqnarray*}
E-MSE\left(\widehat{\beta_{k}}_{(EBQG2)}\right)&=&2c_{k}^{-2}\left[\frac{c_{k}}{\frac{A_{k}}{\alpha_{k}}}-\ln\left(1+\frac{c_{k}}{\frac{A_{k}}{\alpha_{k}}}
\right)\right]\left[n_{k}+\alpha^{2}-2\alpha+1+\frac{u_{k}}{u_{k}+v_{k}}\right]
\end{eqnarray*}

For $i=3,$ we have for the generalized quadratic loss function, and for the
prior $\pi_{2}(a_{k}, b_{k})$, the
 E-MSE of $\widehat{\beta_{k}}$ given by:
\begin{eqnarray*}
E-MSE\left(\widehat{\beta_{k}}_{(EBQG3)}\right)&=&\int_{0}^{1}\int_{0}^{c_{k}}MSE\left(\widehat{\beta_{k}}_{(BQG)}\right)\pi_{3}(a_{k},b_{k})db_{k}da_{k}
\end{eqnarray*}
\begin{eqnarray*}
&=&\int_{0}^{1}\int_{0}^{c_{k}}\frac{n_{k}+a_{k}+\alpha^{2}-2\alpha+1}{(b_{k}+
\frac{A_{k}}{\alpha_{k}})^{2}}\times\frac{2b_{k}}{c_{k}^{2}B(u_{k},v_{k})}a_{k}^{u_{k}-1}(1-a_{k})^{v_{k}-1}db_{k}da_{k};\\
&=&\int_{0}^{1}\frac{2(n_{k}+a_{k}+\alpha^{2}-2\alpha+1)}{c_{k}^{2}B(u_{k},v_{k})}\times
a_{k}^{u_{k}-1}(1-a_{k})^{v_{k}-1}\left(\int_{0}^{c_{k}}\frac{b_{k}}{(b_{k}+
\frac{A_{k}}{\alpha_{k}})^{2}}db_{k}\right)da_{k};\\
&=&\int_{0}^{1}\frac{2(n_{k}+a_{k}+\alpha^{2}-2\alpha+1)}{c_{k}^{2}B(u_{k},v_{k})}\times
a_{k}^{u_{k}-1}(1-a_{k})^{v_{k}-1}\left[\frac{\frac{A_{k}}{\alpha_{k}}}{b_{k}+\frac{A_{k}}{\alpha_{k}}}+\ln\left(b_{k}+\frac{A_{k}}{\alpha_{k}}\right)\right]^{c_{k}}_{0}da_{k};\\
&=&\frac{2}{c_{k}^{2}B(u_{k},v_{k})}\left[-\frac{c_{k}}{\frac{A_{k}}{\alpha_{k}}}+\ln\left(1+\frac{c_{k}}{\frac{A_{k}}{\alpha_{k}}}
\right)\right]\int_{0}^{1}\left[n_{k}+a_{k}+\alpha^{2}-2\alpha+1\right]
a_{k}^{u_{k}-1}(1-a_{k})^{v_{k}-1}da_{k};\\
&=&\frac{2}{c_{k}^{2}B(u_{k},v_{k})}\left[-\frac{c_{k}}{\frac{A_{k}}{\alpha_{k}}}+\ln\left(1+\frac{c_{k}}{\frac{A_{k}}{\alpha_{k}}}
\right)\right]\int_{0}^{1}\left[(n_{k}+\alpha^{2}-2\alpha+1)+a_{k}\right]
a_{k}^{u_{k}-1}(1-a_{k})^{v_{k}-1}da_{k};\\
&=&\frac{2}{c_{k}^{2}B(u_{k},v_{k})}\left[-\frac{c_{k}}{\frac{A_{k}}{\alpha_{k}}}+\ln\left(1+\frac{c_{k}}{\frac{A_{k}}{\alpha_{k}}}
\right)\right]\left[(n_{k}+\alpha^{2}-2\alpha+1)B(u_{k},v_{k})+L\right]\\
&=&\frac{2}{c_{k}^{2}}\left[-\frac{c_{k}}{\frac{A_{k}}{\alpha_{k}}}+\ln\left(1+\frac{c_{k}}{\frac{A_{k}}{\alpha_{k}}}
\right)\right]\left[n_{k}+\alpha^{2}-2\alpha+1+\frac{u_{k}}{u_{k}+v_{k}}.\right]\\
\end{eqnarray*}
Then
\begin{eqnarray}
E-MSE\left(\widehat{\beta_{k}}_{(EBQG3)}\right)&=&
2c_{k}^{-2}\left[-\frac{c_{k}}{\frac{A_{k}}{\alpha_{k}}}+\ln\left(1+\frac{c_{k}}{\frac{A_{k}}{\alpha_{k}}}
\right)\right]\left[n_{k}+\alpha^{2}-2\alpha+1+\frac{u_{k}}{u_{k}+v_{k}}.\right]
\end{eqnarray}
\end{prov}
\begin{remark} From the decompositions resulting from the Theorem above one observes that :
\begin{itemize}
    \item For $\alpha=1$, one obtains the estimator of $\widehat{\beta_{k}}$ under the quadratic loss function as in \cite{MW};
    \item For $\alpha=2$, $\alpha=0$ one gets the estimator of $\widehat{\beta_{k}}$ under the DeGroot and the Entropy loss
    function.
\end{itemize}
Thus, our estimators generalize not only the one associated with the quadratic
loss function of \cite{MW}, but also those associated with the DeGroot and the
Entropy loss functions.
\end{remark}
\section{E-MSE of $\widehat{\beta_{k}}$ under the DeGroot loss function}

\subsection{DeGroot loss function} \cite{D.M.H} introduced several
types of loss functions and then obtained the Bayes estimators under them. An
example of a symmetric loss function is that defined by:

$$ L(\theta,\delta(x))=\left(\frac{\theta-\delta(x)}{\delta(x)}\right)^{2}.$$
Under this loss function, the Bayes estimator is defined by :
$$ \delta_{\pi}(x)=\frac{E_{\pi}(\theta^{2}|x)}{E_{\pi}(\theta|x)}.$$

The E-Bayesian estimator of $\beta_k$ with hyperparameters $a_k$ and $b_k$ is
given by the formula:

$$
\widehat{\beta_{k}}_{(EBD_i)}=\int\int_{\mathcal{D}}\widehat{\beta_{k}}_{(BD)}(a_{k},b_{k})\pi_{i}(a_{k},b_{k})db_{k}da_{k},\quad
i=1,2,3,$$ where $\mathcal{D}$ is the decision space and where
$\widehat{\beta}_{k(BD)}$ is the Bayesian estimator of $\beta_{k}$ define in
Theorem 4.2 of \cite{NnD} and given below:
\begin{eqnarray}
\widehat{\beta_{k}}_{(BD)}(\alpha_k,\beta_k)=
\frac{n_{k}+a_{k}+1}{b_{k}+\frac{A_{k}}{\alpha_{k}}},\quad \mathrm{with}\,\,\,
\alpha_k>0. \label{eq4a}
\end{eqnarray}

A priori distributions defined above will allow us in the following subsection
to determine the E-MSE for the different loss functions of DeGroot.

\subsection{MSE of $\widehat{\beta_{k}}$ under the DeGroot loss function}
The MSE of Bayesian Estimation $\widehat{\beta_{k}}(a_{k},b_{k})$  under the
DeGroot loss function, can be obtained from $(\ref{eq4a})$ and $(\ref{eqla})$
as follows:
\begin{eqnarray}
MSE[\widehat{\beta}_{k(BD)}(a_{k},b_{k})]&=&E\{[{\beta}_{k}-\widehat{\beta}_{k(BD)}(a_{k},b_{k})]^{2}|t\}\label{eqla2},
\end{eqnarray}
then the MSE of $\widehat{\beta_{k}}(a_{k},b_{k})$ is given by:
\begin{eqnarray}
MSE\left[\widehat{\beta}_{k(BD)}(a_{k},b_{k})|t\right]&=&
\frac{n_{k}+a_{k}+1}{(b_{k}+ \frac{A_{k}}{\alpha_{k}})^{2}}
 \qquad with \quad \alpha_{k}>0.
\end{eqnarray}

\begin{prov}
Under the Degroot loss function, the MSE is given by:
\begin{eqnarray*}
MSE\left[\widehat{\beta}_{k(BD)}(a_{k},b_{k})|t\right]
&=& E\left\{[\beta_{k}-\widehat{\beta}_{k(BD)}(a_{k},b_{k})|t]^{2}\right\}\\
&=&E(\beta^{2}_{k}|t)-2E(\beta_{k}|t)\widehat{\beta}_{k(BQG)}(a_{k},b_{k}) +[\widehat{\beta}_{k(BQG)}(a_{k},b_{k})]^{2}\\
&=&\frac{(n_{k}+a_{k}+1)(n_{k}+a_{k})}{\left(b_{k}+ \frac{A_{k}}{\alpha_{k}}
\right)^{2}}-2\left(\frac{n_{k}+a_{k}+1}{b_{k}+
\frac{A_{k}}{\alpha_{k}}}\right)\left(\frac{n_{k}+a_{k}}{b_{k}+
\frac{A_{k}}{\alpha_{k}}}\right)+\left(\frac{n_{k}+a_{k}+1}{b_{k}+
\frac{A_{k}}{\alpha_{k}}}\right)^{2}\\
&=&\frac{(n_{k}+a_{k}+1)^{2}}{(b_{k}+ \frac{A_{k}}{\alpha_{k}})^{2}}
-\frac{(n_{k}+a_{k}+1)(n_{k}+a_{k})}{\left(b_{k}+\frac{A_{k}}{\alpha_{k}}\right)^{2}}\\
&=&\frac{n_{k}+a_{k}+1}{\left(b_{k}+\frac{A_{k}}{\alpha_{k}}\right)^{2}}\left[n_{k}+a_{k}+1-(n_{k}+a_{k})\right]\\
&=&\frac{n_{k}+a_{k}+1}{\left(b_{k}+\frac{A_{k}}{\alpha_{k}}\right)^{2}}.
\end{eqnarray*}
Then
\begin{eqnarray}
MSE\left[\widehat{\beta}_{k(BD)}(a_{k},b_{k})|t\right]&=&\frac{n_{k}+a_{k}+1}{\left(b_{k}+\frac{A_{k}}{\alpha_{k}}\right)^{2}}\qquad
with \quad \alpha_{k}>0.
\end{eqnarray}
\end{prov}

\subsection{Posterior risk of $\widehat{\beta_{k}}$ under DeGroot loss function}

The posterior risk of $\widehat{\beta_{k}}$ is denoted
$PR(\widehat{\beta}_{k(BD)})$. It was defined  under the DeGroot loss function
function \cite{AM1} as:
\begin{eqnarray*}
PR(\widehat{\beta_{k}}_{(BD)})
&=&1-\frac{\left[E(\beta_{k}|t)\right]^{2}}{\left[E(\beta_{k}^{2}|t)\right]}.
\end{eqnarray*}
\begin{theorem}
Under the DeGroot loss function, the posterior risk of $\widehat{\beta_{k}}$
for the Gompertz distribution are given by :
\begin{eqnarray*}
PR(\widehat{\beta_{k}}_{(BD)}) &=&\frac{1}{n_{k}+a_{k}+1}.
\end{eqnarray*}
\end{theorem}

\begin{prov}
Under the DeGroot loss function, the posterior risk of $\widehat{\beta_{k}}$
is:
\begin{eqnarray*}
PR(\widehat{\beta_{k}}_{(BD)})
&=&1-\frac{\left[E((\beta_{k})|t)\right]^{2}}{\left[E(\beta_{k}^{2}|t)\right]}\\
&=&1-\left(\frac{n_{k}+a_{k}}{b_{k}+\frac{A_{k}}{\alpha_{k}}}\right)^{2}\times\frac{\left(b_{k}+\frac{A_{k}}{\alpha_{k}}\right)^{2}}{(n_{k}+a_{k}+1)(n_{k}+a_{k})}\\
&=&1-\frac{n_{k}+a_{k}}{n_{k}+a_{k}+1}\\
&=&\frac{1}{n_{k}+a_{k}+1}.
\end{eqnarray*}
Then
\begin{eqnarray*}
PR(\widehat{\beta_{k}}_{(BD)}) &=&\frac{1}{n_{k}+a_{k}+1}.
\end{eqnarray*}
\end{prov}

 \subsection{E-MSE of $\widehat{\beta_{k}}$ under DeGroot loss function}
\begin{theorem}
Under DeGroot's loss function, the E-MSEs of $\widehat{\beta_{k}}$ with the
priors $\pi_{i}(a_{k}, b_{k}),$ $i\in\{1, 2, 3\}$ are given by:
\begin{eqnarray}
\left\{\begin{array}{r@{~}c@{~}l}
E-MSE\left(\widehat{\beta_{k}}_{(EBD1)}\right)&=& \displaystyle
\frac{\left[n_{k}+\frac{u_{k}}{u_{k}+v_{k}}+1\right]}{\frac{A_{k}}{\alpha_{k}}\left(c_{k}+\frac{A_{k}}{\alpha_{k}}\right)}\\[0.25cm]
E-MSE\left(\widehat{\beta_{k}}_{(EBD2)}\right)&=& \displaystyle
\frac{2}{c_{k}^{2}}\left[\frac{c_{k}}{\frac{A_{k}}{\alpha_{k}}}-\ln\left(1+\frac{c_{k}}{\frac{A_{k}}{\alpha_{k}}}
\right)\right]\left[n_{k}+\frac{u_{k}}{u_{k}+v_{k}}+1\right]\\[0.25cm]
E-MSE\left(\widehat{\beta_{k}}_{(EBD3)}\right)&=&\displaystyle
\frac{2}{c_{k}^{2}}\left[-\frac{c_{k}}{\frac{A_{k}}{\alpha_{k}}}+\ln\left(1+\frac{c_{k}}{\frac{A_{k}}{\alpha_{k}}}
\right)\right]\left[n_{k}+\frac{u_{k}}{u_{k}+v_{k}}+1\right]
\end{array}\right.\label{systr2}
\end{eqnarray}
where $\alpha_{k}>0,\,\,\, 0<a_k<1\,\,\,and \,\,\,0<b_k<c_k.$
\end{theorem}

\begin{prov}
For $i=1,$ under DeGroot's loss function, and for the prior $\pi_{1}(a_{k},
b_{k})$, the E-MSE  of $\widehat{\beta_{k}}$ is given by:
\begin{eqnarray*}
E-MSE\left(\widehat{\beta_{k}}_{(EBD1)}\right)&=&\int_{0}^{1}\int_{0}^{c_{k}}MSE\left(\widehat{\beta_{k}}_{(BD)}\right)\pi_{1}(a_{k},b_{k})db_{k}da_{k}\\
&=&\int_{0}^{1}\int_{0}^{c_{k}}\frac{n_{k}+a_{k}+1}{(b_{k}+
\frac{A_{k}}{\alpha_{k}})^{2}}\times\frac{1}{c_{k}B(u_{k},v_{k})}\times a_{k}^{u_{k}-1}(1-a_{k})^{v_{k}-1}db_{k}da_{k};\\
&=&\int_{0}^{1}\frac{1}{c_{k}B(u_{k},v_{k})}\times
a_{k}^{u_{k}-1}(1-a_{k})^{v_{k}-1}\times\left(\int_{0}^{c_{k}}\frac{n_{k}+a_{k}+1}{(b_{k}+
\frac{A_{k}}{\alpha_{k}})^{2}}db_{k}\right)da_{k};\\
&=&\int_{0}^{1}\frac{n_{k}+a_{k}+1}{c_{k}B(u_{k},v_{k})}\times
a_{k}^{u_{k}-1}(1-a_{k})^{v_{k}-1}\times\left(\int_{0}^{c_{k}}\frac{1}{(b_{k}+
\frac{A_{k}}{\alpha_{k}})^{2}}db_{k}\right)da_{k};\\
&=&\int_{0}^{1}\frac{n_{k}+a_{k}+1}{c_{k}B(u_{k},v_{k})}\times
a_{k}^{u_{k}-1}(1-a_{k})^{v_{k}-1}\times\left[\frac{-1}{b_{k}+
\frac{A_{k}}{\alpha_{k}}}\right]^{c_{k}}_{0}da_{k};\\
&=&\frac{1}{c_{k}B(u_{k},v_{k})}\times\frac{c_{k}}{\frac{A_{k}}{\alpha_{k}}\left(c_{k}+\frac{A_{k}}{\alpha_{k}}\right)}\int_{0}^{1}\left[n_{k}+a_{k}+1\right]\times
a_{k}^{u_{k}-1}(1-a_{k})^{v_{k}-1}da_{k};\\
&=&\frac{1}{c_{k}B(u_{k},v_{k})}\times\frac{c_{k}}{\frac{A_{k}}{\alpha_{k}}\left(c_{k}+\frac{A_{k}}{\alpha_{k}}\right)}\times
I_{1}\\
&=&\frac{1}{c_{k}B(u_{k},v_{k})}\times\frac{c_{k}}{\frac{A_{k}}{\alpha_{k}}\left(c_{k}+\frac{A_{k}}{\alpha_{k}}\right)}\times
B(u_{k},v_{k})\left[n_{k}+\frac{u_{k}}{u_{k}+v_{k}}+1\right].\\
&=&\frac{\left[n_{k}+\frac{u_{k}}{u_{k}+v_{k}}+1\right]}{\frac{A_{k}}{\alpha_{k}}\left(c_{k}+\frac{A_{k}}{\alpha_{k}}\right)}.
\end{eqnarray*}
 Thus,we have:
\begin{eqnarray*}
 E-MSE\left(\widehat{\beta_{k}}_{(EBD1)}\right)&=&\frac{\left[n_{k}+\frac{u_{k}}{u_{k}+v_{k}}+1\right]}{\frac{A_{k}}{\alpha_{k}}\left(c_{k}+\frac{A_{k}}{\alpha_{k}}\right)}.\label{eqq3}
 \end{eqnarray*}
For $i=2$, under DeGroot's loss function, and for the a priori
 $\pi_{2}(a_{k}, b_{k})$, the E-MSE of $\widehat{\beta_{k}}$ is given by:
\begin{eqnarray*}
E-MSE\left(\widehat{\beta_{k}}_{(EBD2)}\right)&=&\int_{0}^{1}\int_{0}^{c_{k}}MSE\left(\widehat{\beta_{k}}_{(BD)}\right)\pi_{3}(a_{k},b_{k})db_{k}da_{k}\\
&=&\int_{0}^{1}\int_{0}^{c_{k}}\frac{n_{k}+a_{k}+1}{(b_{k}+
\frac{A_{k}}{\alpha_{k}})^{2}}\times\frac{2}{c_{k}^{2}B(u_{k},v_{k})}(c_{k}-b_{k})\times a_{k}^{u_{k}-1}(1-a_{k})^{v_{k}-1}db_{k}da_{k};\\
&=&\int_{0}^{1}\frac{2(n_{k}+a_{k}+1)}{c_{k}^{2}B(u_{k},v_{k})}\times
a_{k}^{u_{k}-1}(1-a_{k})^{v_{k}-1}\left(\int_{0}^{c_{k}}\frac{c_{k}-b_{k}}{(b_{k}+
\frac{A_{k}}{\alpha_{k}})^{2}}db_{k}\right)da_{k};\\
&=&\int_{0}^{1}\frac{2(n_{k}+a_{k}+1)}{c_{k}^{2}B(u_{k},v_{k})}\times
a_{k}^{u_{k}-1}(1-a_{k})^{v_{k}-1}\left[\frac{-\left(c_{k}+\frac{A_{k}}{\alpha_{k}}\right)}{b_{k}+\frac{A_{k}}{\alpha_{k}}}-\ln\left(b_{k}+\frac{A_{k}}{\alpha_{k}}\right)\right]^{c_{k}}_{0}da_{k};\\
&=&\frac{2}{c_{k}^{2}B(u_{k},v_{k})}\left[\frac{c_{k}}{\frac{A_{k}}{\alpha_{k}}}-\ln\left(1+\frac{c_{k}}{\frac{A_{k}}{\alpha_{k}}}
\right)\right]\int_{0}^{1}\left[n_{k}+a_{k}+1\right]\times
a_{k}^{u_{k}-1}(1-a_{k})^{v_{k}-1}da_{k};\\
&=&\frac{2}{c_{k}^{2}B(u_{k},v_{k})}\left[\frac{c_{k}}{\frac{A_{k}}{\alpha_{k}}}-\ln\left(1+\frac{c_{k}}{\frac{A_{k}}{\alpha_{k}}}
\right)\right]\times
B(u_{k},v_{k})\left[n_{k}+\frac{u_{k}}{u_{k}+v_{k}}+1\right]\\
&=&\frac{2}{c_{k}^{2}B(u_{k},v_{k})}\times\left[\frac{c_{k}}{\frac{A_{k}}{\alpha_{k}}}-\ln\left(1+\frac{c_{k}}{\frac{A_{k}}{\alpha_{k}}}
\right)\right]\times B(u_{k},v_{k})\left[n_{k}+\frac{u_{k}}{u_{k}+v_{k}}+1\right]\\
&=&\frac{2}{c_{k}^{2}}\left[\frac{c_{k}}{\frac{A_{k}}{\alpha_{k}}}-\ln\left(1+\frac{c_{k}}{\frac{A_{k}}{\alpha_{k}}}
\right)\right]\left[n_{k}+\frac{u_{k}}{u_{k}+v_{k}}+1\right].
\end{eqnarray*}
Then
\begin{eqnarray*}
E-MSE\left(\widehat{\beta_{k}}_{(EBD2)}\right)&=&\frac{2}{c_{k}^{2}}\left[\frac{c_{k}}{\frac{A_{k}}{\alpha_{k}}}-\ln\left(1+\frac{c_{k}}{\frac{A_{k}}{\alpha_{k}}}
\right)\right]\left[n_{k}+\frac{u_{k}}{u_{k}+v_{k}}+1\right].
\end{eqnarray*}
For $i=3,$ under DeGroot's loss function, and for the a priori distribution
$\pi_{3}(a_{k}, b_{k})$, the E-MSE estimator of $\widehat{\beta_{k}}$  is given
by:
\begin{eqnarray*}
E-MSE\left(\widehat{\beta_{k}}_{(EBD3)}\right)&=&\int_{0}^{1}\int_{0}^{c_{k}}MSE\left(\widehat{\beta_{k}}_{(BD)}\right)\pi_{3}(a_{k},b_{k})db_{k}da_{k}\\
&=&\int_{0}^{1}\int_{0}^{c_{k}}\frac{n_{k}+a_{k}+1}{(b_{k}+
\frac{A_{k}}{\alpha_{k}})^{2}}\times\frac{2b_{k}}{c_{k}^{2}B(u_{k},v_{k})}a_{k}^{u_{k}-1}(1-a_{k})^{v_{k}-1}db_{k}da_{k};\\
&=&\int_{0}^{1}\frac{2(n_{k}+a_{k}+1)}{c_{k}^{2}B(u_{k},v_{k})}\times
a_{k}^{u_{k}-1}(1-a_{k})^{v_{k}-1}\left(\int_{0}^{c_{k}}\frac{b_{k}}{(b_{k}+
\frac{A_{k}}{\alpha_{k}})^{2}}db_{k}\right)da_{k};\\
&=&\int_{0}^{1}\frac{2(n_{k}+a_{k}+1)}{c_{k}^{2}B(u_{k},v_{k})}\times
a_{k}^{u_{k}-1}(1-a_{k})^{v_{k}-1}\left[\frac{\frac{A_{k}}{\alpha_{k}}}{b_{k}+\frac{A_{k}}{\alpha_{k}}}+\ln\left(b_{k}+\frac{A_{k}}{\alpha_{k}}\right)\right]^{c_{k}}_{0}da_{k};\\
&=&\frac{2}{c_{k}^{2}B(u_{k},v_{k})}\left[-\frac{c_{k}}{\frac{A_{k}}{\alpha_{k}}}+\ln\left(1+\frac{c_{k}}{\frac{A_{k}}{\alpha_{k}}}
\right)\right]\int_{0}^{1}\left[n_{k}+a_{k}+1\right]
a_{k}^{u_{k}-1}(1-a_{k})^{v_{k}-1}da_{k};\\
&=&\frac{2}{c_{k}^{2}B(u_{k},v_{k})}\times\left[-\frac{c_{k}}{\frac{A_{k}}{\alpha_{k}}}+\ln\left(1+\frac{c_{k}}{\frac{A_{k}}{\alpha_{k}}}
\right)\right]\times
B(u_{k},v_{k})\left[n_{k}+\frac{u_{k}}{u_{k}+v_{k}}+1\right]\\
&=&\frac{2}{c_{k}^{2}B(u_{k},v_{k})}\left[-\frac{c_{k}}{\frac{A_{k}}{\alpha_{k}}}+\ln\left(1+\frac{c_{k}}{\frac{A_{k}}{\alpha_{k}}}
\right)\right]\times B(u_{k},v_{k})\left[n_{k}+\frac{u_{k}}{u_{k}+v_{k}}+1\right]\\
&=&\frac{2}{c_{k}^{2}}\left[-\frac{c_{k}}{\frac{A_{k}}{\alpha_{k}}}+\ln\left(1+\frac{c_{k}}{\frac{A_{k}}{\alpha_{k}}}
\right)\right]\left[n_{k}+\frac{u_{k}}{u_{k}+v_{k}}+1\right].
\end{eqnarray*}
Then
\begin{eqnarray*}
E-MSE\left(\widehat{\beta_{k}}_{(EBD3)}\right)&=&\frac{2}{c_{k}^{2}}\left[-\frac{c_{k}}{\frac{A_{k}}{\alpha_{k}}}+\ln\left(1+\frac{c_{k}}{\frac{A_{k}}{\alpha_{k}}}
\right)\right]\left[n_{k}+\frac{u_{k}}{u_{k}+v_{k}}+1\right].
\end{eqnarray*}
\end{prov}

\section{E-Bayesian estimation for the entropy loss function}

\subsection{Entropy loss function}
\cite{RC} proposed a loss function which results from the Linex loss function
called the entropy loss function, defined by:
$$ L_{E}(\theta,d)\propto\left(\frac{d}{\theta}\right)^{p}-p\ln\left(\frac{d}{\theta}\right)-1.$$
$ L_{E}(\theta,d)$ is minimal at $d=\theta$. \\
The Bayes estimator of the parameter $\theta$ under this loss function is
defined by :$$ \delta(x)=\left(E_{\theta}(\theta)^{-p}\right)^{\frac{-1}{p}}.$$

The E-Bayesian estimator of $\beta_k$ for the hyperparameters $a_k$ and $b_k$
is given by the formula :
$$
\widehat{\beta_{k}}_{(EBE_i)}=\int\int_{\mathcal{D}}\widehat{\beta_{k}}_{(BE)}(a_{k},b_{k})\pi_{i}(a_{k},b_{k})db_{k}da_{k},\quad
i=1,2,3,$$ where $\mathcal{D}$ is the decision space and
$\widehat{\beta_{k}}_{(BE)}$ is the Bayesian estimator of $\beta_{k}$ defined
by:

\begin{eqnarray}
\widehat{\beta_{k}}_{(BE)}(\alpha_k,\beta_k)=\left[\frac{1}{\left(b_k+\frac{A_k}{\alpha_k}\right)^{-1}}
\times\frac{\Gamma(n_k+a_k-p)}{\Gamma(n_k+a_k)}\right]^{-1/p},\quad
\mathrm{with}\,\,\, \alpha_k>0. \label{eqadf}
\end{eqnarray}

\subsection{MSE of $\widehat{\beta_{k}}$ under The Entropy loss function}
The MSE of Bayesian estimation $\widehat{\beta_{k}}$  under The entropy loss
function, can be obtained from $(\ref{eqla})$ and $(\ref{eqadf})$ as follows:
\begin{eqnarray}
\widehat{\beta}_{k(BE)}(a_{k},b_{k}) &=&\frac{n_{k}+a_{k}-1}{b_{k}+
\frac{A_{k}}{\alpha_{k}}}, \qquad with \quad \alpha_{k}>0. \label{eqadf1}
\end{eqnarray}

Then the MSE of $\widehat{\beta_{k}}$ is given by:
\begin{eqnarray}
MSE\left[\widehat{\beta}_{k(BE)}(a_{k},b_{k})|t\right]&=&
\frac{n_{k}+a_{k}+1}{(b_{k}+ \frac{A_{k}}{\alpha_{k}})^{2}}
 \qquad with \quad \alpha_{k}>0. \label{eqadf11}
\end{eqnarray}

\begin{prov}
 Under the entropy loss function, the MSE of $\widehat{\beta_{k}}$ is given by:
\begin{eqnarray*}
MSE\left[\widehat{\beta}_{k(BE)}(a_{k},b_{k})|t\right]
&=& E\left\{[\beta_{k}-\widehat{\beta}_{k(BE)}(a_{k},b_{k})|t]^{2}\right\}\\
&=&E(\beta^{2}_{k}|t)-2E(\beta_{k}|t)\widehat{\beta}_{k(BQG)}(a_{k},b_{k}) +[\widehat{\beta}_{k(BQG)}(a_{k},b_{k})]^{2}\\
&=&\frac{(n_{k}+a_{k}+1)(n_{k}+a_{k})}{\left(b_{k}+ \frac{A_{k}}{\alpha_{k}}
\right)^{2}}-2\left(\frac{n_{k}+a_{k}-1}{b_{k}+
\frac{A_{k}}{\alpha_{k}}}\right)\left(\frac{n_{k}+a_{k}}{b_{k}+
\frac{A_{k}}{\alpha_{k}}}\right)+\left(\frac{n_{k}+a_{k}-1}{b_{k}+
\frac{A_{k}}{\alpha_{k}}}\right)^{2}\\
&=&\frac{(n_{k}+a_{k}+1)(n_{k}+a_{k})}{\left(b_{k}+ \frac{A_{k}}{\alpha_{k}}
\right)^{2}}+\frac{(n_{k}+a_{k}-1)(n_{k}+a_{k}-1 -2(n_{k}+a_{k})}{\left(b_{k}+
\frac{A_{k}}{\alpha_{k}}\right)^{2}}\\
&=&\frac{(n_{k}+a_{k}+1)(n_{k}+a_{k})}{\left(b_{k}+ \frac{A_{k}}{\alpha_{k}}
\right)^{2}}-\frac{(n_{k}+a_{k}-1)(n_{k}+a_{k}+1)}{\left(b_{k}+
\frac{A_{k}}{\alpha_{k}}\right)^{2}}\\
&=&\frac{n_{k}+a_{k}+1}{\left(b_{k}+ \frac{A_{k}}{\alpha_{k}} \right)^{2}}.
\end{eqnarray*}
Then
\begin{eqnarray}
MSE\left[\widehat{\beta}_{k(BE)}(a_{k},b_{k})|t\right]&=&\frac{n_{k}+a_{k}+1}{\left(b_{k}+\frac{A_{k}}{\alpha_{k}}\right)^{2}}\qquad
with \quad \alpha_{k}>0.
\end{eqnarray}
\end{prov}

\begin{remark}
\begin{enumerate}
\item  We observe that the mean square error under the Degroot loss
function is the same as under the entropic loss function.
\begin{eqnarray*}
MSE\left[\widehat{\beta}_{k(BD)}(a_{k},b_{k})|t\right]=
MSE\left[\widehat{\beta}_{k(BE)}(a_{k},b_{k})|t\right]=
\frac{n_{k}+a_{k}+1}{\left(b_{k}+\frac{A_{k}}{\alpha_{k}}\right)^{2}}\qquad
with \quad \alpha_{k}>0.
\end{eqnarray*}

 \item By assigning the values $0$ and $1$ to $\alpha$, the mean
 square error under the generalized quadratic loss function is the same as
 under the entropy and Degroot loss function.
\end{enumerate}

\begin{eqnarray*}
MSE\left[\widehat{\beta}_{k(BD)}(a_{k},b_{k})|t\right]=
MSE\left[\widehat{\beta}_{k(BE)}(a_{k},b_{k})|t\right]=
MSE\left[\widehat{\beta}_{k(BQG)}(a_{k},b_{k})|t\right].
\end{eqnarray*}

\end{remark}

\subsection{Posterior risk of $\widehat{\beta_{k}}$ under entropy loss function}

Let denote the posterior risk of $\widehat{\beta_{k}}$ by $PR(\widehat{\beta}_{k(BQ)})$; it was defined under the entropy loss function
by \cite{AM1} as:
\begin{eqnarray*}
PR(\widehat{\beta_{k}}_{(BE)})
&=&E\left[log(\beta_{k})|t\right]+log\left[E(\beta_{k}^{-1}|t)\right].\\
\end{eqnarray*}
\begin{theorem}
Under the entropy loss function, the posterior risk of $\widehat{\beta_{k}}$
for Gompertz distribution are given by :
\begin{eqnarray*}
PR(\widehat{\beta_{k}}_{(BE)})
&=&Polygamma(0,n_{k}+a_{k})-log\left[b_{k}+\frac{A_{k}}{\alpha_{k}}\right].
\end{eqnarray*}
\end{theorem}

\begin{prov}
Under the entropy loss function, the posterior risk of $\widehat{\beta_{k}}$
is:
\begin{eqnarray*}
PR(\widehat{\beta_{k}}_{(BE)})
&=&E\left[log(\beta_{k})|t\right]+log\left[E(\beta_{k}^{-1}|t)\right].\\
\end{eqnarray*}
Deriving  separately  $ E\left[log(\beta_{k}|t)\right]$ and
 $log\left[E(\beta_{k}^{-1}|t)\right]$; \\

 $$ E(\beta_{k}^{-1}|t)
=\frac{b_{k}+\frac{A_{k}}{\alpha_{k}}}{n_{k}+a_{k}-1}.$$ We have
\begin{eqnarray*}
log\left[E(\beta_{k}^{-1}|t)\right]
&=&log\left[\frac{b_{k}+\frac{A_{k}}{\alpha_{k}}}{n_{k}+a_{k}-1}\right]\\
&=&log\left[b_{k}+\frac{A_{k}}{\alpha_{k}}\right]-log\left[{n_{k}+a_{k}-1}\right].\\
\end{eqnarray*}
Then
\begin{eqnarray}
log\left[E(\beta_{k}^{-1}|t)\right]
&=&ln\left[b_{k}+\frac{A_{k}}{\alpha_{k}}\right]-ln\left[{n_{k}+a_{k}-1}\right].\label{z1}
\end{eqnarray}

For $log\left[E(\beta_{k}^{-1}|t)\right]$ we have:
\begin{eqnarray*}
E\left[log(\beta_{k}|t)\right]
&=&\int_{0}^{\infty}log(\beta_{k})\pi(\beta_{k}|t)d\beta_{k}\\
&=&\int_{0}^{\infty}log(\beta_{k})\frac{\beta_{k}^{n_{k}+a_{k}-1}}{\Gamma(n_{k}+a_{k})}\left(b_{k}+\frac{A_{k}}{\alpha_{k}} \right)^{n_{k}+a_{k}} \exp \left\lbrace - \beta_{k}(b_{k}+\frac{A_{k}}{\alpha_{k}})\right\rbrace d\beta_{k}\\
&=&\frac{\left(b_{k}+\frac{A_{k}}{\alpha_{k}} \right)^{n_{k}+a_{k}}}{\Gamma(n_{k}+a_{k})} \int_{0}^{\infty} log(\beta_{k})\beta_{k}^{n_{k}+a_{k}-1} \exp \left\lbrace - \beta_{k}(b_{k}+\frac{A_{k}}{\alpha_{k}})\right\rbrace d\beta_{k} \qquad \\
&=&\frac{\left(b_{k}+\frac{A_{k}}{\alpha_{k}} \right)^{n_{k}+a_{k}}}{\Gamma(n_{k}+a_{k})} \int_{0}^{\infty} log\left(\frac{t}{b_{k}+\frac{A_{k}}{\alpha_{k}}}\right)\frac{t^{n_{k}+a_{k}-1}}{(b_{k}+\frac{A_{k}}{\alpha_{k}})^{n_{k}+a_{k}-1}}\exp(-t)\frac{dt}{(b_{k}+\frac{A_{k}}{\alpha_{k}})}\qquad \\
&=&\frac{1}{\Gamma(n_{k}+a_{k})} \int_{0}^{\infty} log\left(\frac{t}{b_{k}+\frac{A_{k}}{\alpha_{k}}}\right)t^{n_{k}+a_{k}-1}\exp(-t)dt  \qquad \\
&=&\frac{1}{\Gamma(n_{k}+a_{k})} \int_{0}^{\infty}\left[log(t)-log\left(b_{k}+\frac{A_{k}}{\alpha_{k}}\right)\right]t^{n_{k}+a_{k}-1}\exp(-t)dt  \qquad \\
&=&\frac{1}{\Gamma(n_{k}+a_{k})}\left[ \int_{0}^{\infty}log(t)t^{n_{k}+a_{k}-1}\exp(-t)dt - \int_{0}^{\infty}log\left(b_{k}+\frac{A_{k}}{\alpha_{k}}\right)t^{n_{k}+a_{k}-1}\exp(-t)dt\right]\qquad \\
&=&\frac{1}{\Gamma(n_{k}+a_{k})}\left[ \int_{0}^{\infty}log(t)t^{n_{k}+a_{k}-1}\exp(-t)dt -log\left(b_{k}+\frac{A_{k}}{\alpha_{k}}\right)\int_{0}^{\infty}t^{n_{k}+a_{k}-1}\exp(-t)dt\right]\qquad \\
&=&\frac{1}{\Gamma(n_{k}+a_{k})}\int_{0}^{\infty}log(t)t^{n_{k}+a_{k}-1}\exp(-t)dt -\frac{1}{\Gamma(n_{k}+a_{k})}log\left(b_{k}+\frac{A_{k}}{\alpha_{k}}\right)\Gamma(n_{k}+a_{k})\qquad \\
&=&\frac{1}{\Gamma(n_{k}+a_{k})}\int_{0}^{\infty}log(t)t^{n_{k}+a_{k}-1}\exp(-t)dt -log\left(b_{k}+\frac{A_{k}}{\alpha_{k}}\right)\qquad \\
&=&\frac{\Gamma^{\prime}(n_{k}+a_{k})}{\Gamma(n_{k}+a_{k})}-log\left(b_{k}+\frac{A_{k}}{\alpha_{k}}\right). \qquad \\
\end{eqnarray*}
Then we have
\begin{eqnarray}
E\left[log(\beta_{k}|t)\right]
&=&\frac{\Gamma^{\prime}(n_{k}+a_{k})}{\Gamma(n_{k}+a_{k})}-log\left(b_{k}+\frac{A_{k}}{\alpha_{k}}\right).\label{z}
\end{eqnarray}

So the sum of ($\ref{z}$) and ($\ref{z1}$) gives:
\begin{eqnarray*}
PR\left[\widehat{\beta_{k}}_{(BE)}\right]
&=&E\left[log(\beta_{k})|t\right]+log\left[E(\beta_{k}^{-1}|t)\right]\\
%&=&\frac{\Gamma^{\prime}(n_{k}+a_{k})}{\Gamma(n_{k}+a_{k})}-ln\left(b_{k}+\frac{A_{k}}{\alpha_{k}}\right)+ln\left(b_{k}+\frac{A_{k}}{\alpha_{k}}\right)-ln\left({n_{k}+a_{k}-1}\right)\\
&=&\frac{\Gamma^{\prime}(n_{k}+a_{k})}{\Gamma(n_{k}+a_{k})}-log\left[b_{k}+\frac{A_{k}}{\alpha_{k}}\right]\\
&=&\psi(n_{k}+a_{k})-ln \left[b_{k}+\frac{A_{k}}{\alpha_{k}}\right]\\
&=&Polygamma(0,n_{k}+a_{k})-ln\left[b_{k}+\frac{A_{k}}{\alpha_{k}}\right].
\end{eqnarray*}
Then
\begin{eqnarray*}
PR\left[\widehat{\beta_{k}}_{(BE)}\right]
&=&Polygamma(0,n_{k}+a_{k})-log\left[b_{k}+\frac{A_{k}}{\alpha_{k}}\right].
\end{eqnarray*}
\end{prov}

\subsection{E- MSE of $\widehat{\beta_{k}}$  under entropy loss function}
\begin{theorem}
Under the entropy loss function, the E-MSEs of $\widehat{\beta_{k}}$ obtained
with the priors $\pi_i(a_{k}, b_{k})$, $i\in\{1, 2, 3\}$ are given respectively
by:

\begin{eqnarray}
\left\{\begin{array}{r@{~}c@{~}l}
E-MSE\left(\widehat{\beta_{k}}_{(EBE1)}\right)&=&\frac{\left[n_{k}+\frac{u_{k}}{u_{k}+v_{k}}+1\right]}{\frac{A_{k}}{\alpha_{k}}\left(c_{k}+\frac{A_{k}}{\alpha_{k}}\right)}\\[0.25cm]
E-MSE\left(\widehat{\beta_{k}}_{(EBE2)}\right)&=&\frac{2}{c_{k}^{2}}\left[\frac{c_{k}}{\frac{A_{k}}{\alpha_{k}}}-\ln\left(1+\frac{c_{k}}{\frac{A_{k}}{\alpha_{k}}}
\right)\right]\left[n_{k}+\frac{u_{k}}{u_{k}+v_{k}}+1\right]\\[0.25cm]
E-MSE\left(\widehat{\beta_{k}}_{(EBE3)}\right)&=&\frac{2}{c_{k}^{2}}\left[-\frac{c_{k}}{\frac{A_{k}}{\alpha_{k}}}+\ln\left(1+\frac{c_{k}}{\frac{A_{k}}{\alpha_{k}}}
\right)\right]\left[n_{k}+\frac{u_{k}}{u_{k}+v_{k}}+1\right]
\end{array}\right.\label{systr3}
\end{eqnarray}
with $\alpha_{k}>0,\,\,\, 0<a_k<1\,\,\,and \,\,\,0<b_k<c_k.$
\end{theorem}
The proof in this section is identical to that under the DeGroot loss function
because the have the same MSE.

\subsection{Monte carlo simulation}
In this section, we present Monte Carlo simulation results to evaluate the performance of the Bayesian and E-Bayesian estimates under several loss functions, comparing them in terms of their mean squared error (MSE) and expected MSE (E-MSE).

Consider two competing failure modes, and according to \cite{MW}, different
values of the prior parameters did not change the previous conclusion, so we
give the values of the prior parameters $u_{k}$, $v_{k}$, and $c_{k}$ for
competing failure modes 1 and 2 as $(u_{1}, v_{1}, c_{1})=(4, 5, 0.1)$ and
$(u_{2},  v_{2}, c_{2})=(6, 7, 0.2)$, respectively. Generate $a_{k}$ and
$b_{k}$ from beta and uniform priors ($\ref{systr}$), respectively.\\ For given
values of $a_{k}$ and $b_{k}$, generate $\beta_{k}$ from the Gamma prior
$\pi(\beta_{k}$).
\\For known values of $\alpha_{k}$, generate the Type-I PHC sample
from Gompertz ($\alpha_{k}$,$\beta_{k}$) for
competing mode $k$ according to the algorithm proposed by \cite{AM1}.\\Take the
terminal time $\tau = 1.5$, $n=12,20,50,100$, $r=2,3,5,7,9,11$ and the
pre-fixed scheme $(r_{1},r_{2}, r_{3},...,r_{r})$ shown in table $1$.\\Repeat
$1000$ time for each given $n$,$r$ and censoring scheme, MSE and E-MSE of
Bayesian and E-Bayesian are shown in table 1 to 4.

\begin{table}[H]
\small
\setlength{\tabcolsep}{3pt} % R�duit l'espacement entre les colonnes
\resizebox{\textwidth}{!}{%
\begin{tabular}{ccccccllll}
\toprule
$n$ & $r$ & $(r_1, \dots, r_r)$ & \multicolumn{1}{c}{MSE } &E-MSE 1& E-MSE 2 & E-MSE 3 \\
\midrule
\multirow{2}{*}{12} & \multirow{2}{*}{2} & \multirow{2}{*}{(5,5)} & 0.359 440 733 & 4.105 358 e-10 & 4.198 589 e-10 & 9.081 385 e-07 \\
 & \multirow{2}{*}{3} & \multirow{2}{*}{(3,3,3)} & 0.358 844 437 & 8.540 851 e-10 & 8.872 484 e-10& 3.830 914 e-06 \\
 & \multirow{2}{*}{5} & \multirow{2}{*}{(2,1,1,1,2)} & 0.356 929 197 & 2.315 729 e-09 & 2.502 974 e-09 & 2.682 199 e-05\\
\midrule
\multirow{2}{*}{20} & \multirow{2}{*}{3} & \multirow{2}{*}{(6,5,6)} & 0.359 904 450& 5.918 144 e-12 & 5.983 284 e-12  & 2.614 860 e-08 \\
 & \multirow{2}{*}{5} & \multirow{2}{*}{(3,3,3,3,3)} & 0.359 506 737& 6.108 542 e-11 & 6.301 573 e-11 & 6.894 385 e-07 \\
 & \multirow{2}{*}{7} & \multirow{2}{*}{(2, ..., 2,1)} & 0.359 099 764 & 1.067 170 e-10 & 1.120 817 e-10 & 2.285 898 e-06 \\
\midrule
\multirow{2}{*}{50} & \multirow{2}{*}{5} & \multirow{2}{*}{(9,9,9,9,9)} & 0.359 989 520& 2.795 693 e-14 & 2.808 393 e-14  & 3.109 395 e-10 \\
& \multirow{2}{*}{7} & \multirow{2}{*}{(6,6,6,6,6,6,7)} & 0.359 976 207& 7.615 130 e-14 & 7.676 035 e-14 & 1.594 598 e-10 \\
& \multirow{2}{*}{9} & \multirow{2}{*}{(3,5,5,5,5,5,5,5,3)} & 0.359 944 916 & 2.513 310 e-13 & 2.547 809 e-13 & 8.521 816 e-09 \\
\midrule
\multirow{2}{*}{100} & \multirow{2}{*}{7} & \multirow{2}{*}{(13,13,13,13,13,13,15)} & 0.359 998 665 & 2.402 188 e-16 & 2.406 689 e-16 & 5.013 368 e-12 \\
& \multirow{2}{*}{9} & \multirow{2}{*}{(10,10,10,10,10,10,10,10,11)} & 0.359 995 393 & 1.766 747 e-15 & 1.773 737 e-15 & 5.958 649 e-11 \\
& \multirow{2}{*}{11} & \multirow{2}{*}{(8,8,8,8,8,8,8,8,8,8,9)} & 0.359 992 123 & 3.501 690 e-15 & 3.521 621 e-15 & 1.739 103 e-10\\
\bottomrule
\end{tabular}
} \centering \caption{Comparaison of the MSE and E-MSE of $\hat{\beta}_1$ under
quadratic loss function
 (E-MSE($\hat{\beta}_1$(EBQi))= E-MSE i, $i=1,2,3$)}.
\end{table}
This table presents the Comparaison of the MSE and E-MSE of $\hat{\beta}_1$
under quadratic loss function. For $i=1,2,3$ then $(MSE>E-MSEi)$
\begin{table}[H]
\small
\setlength{\tabcolsep}{3pt} % R�duit l'espacement entre les colonnes
\resizebox{\textwidth}{!}{%
\begin{tabular}{ccccccllll}
\toprule
$n$ & $r$ & $(r_1, \dots, r_r)$ & \multicolumn{1}{c}{MSE } &E-MSE 1& E-MSE 2 & E-MSE 3 \\
\midrule
\multirow{2}{*}{12} & \multirow{2}{*}{2} & \multirow{2}{*}{(5,5)} & 0.638 675 013 & 1.291 202 e-09 & 1.330 440 e-09 & 2.868 168 e-06 \\
 & \multirow{2}{*}{3} & \multirow{2}{*}{(3,3,3)} & 0.637 262 888 & 2.678 105 e-09 & 2.817 633 e-09& 1.209 743 e-06 \\
 & \multirow{2}{*}{5} & \multirow{2}{*}{(2,1,1,1,2)} & 0.632 730 587 & 7.205 848 e-09 & 7.993 129 e-09 & 8.467 903 e-05\\
\midrule
\multirow{2}{*}{20} & \multirow{2}{*}{3} & \multirow{2}{*}{(6,5,6)} & 0.639 639 282& 4.725 812 e-11 & 4.813 677 e-11  & 2.096 707 e-07 \\
 & \multirow{2}{*}{5} & \multirow{2}{*}{(3,3,3,3,3)} & 0.638 831 198& 1.918 715 e-10 & 1.999 984 e-10 & 2.178 021 e-06 \\
 & \multirow{2}{*}{7} & \multirow{2}{*}{(2, ..., 2,1)} & 0.637 867 140 & 3.340 642 e-10 & 3.566 449 e-10 & 7.220 957 e-06 \\
\midrule
\multirow{2}{*}{50} & \multirow{2}{*}{5} & \multirow{2}{*}{(9,9,9,9,9)} & 0.639 963 822& 1.871 377 e-13 & 1.885 074 e-13  & 2.084 531 e-09 \\
& \multirow{2}{*}{7} & \multirow{2}{*}{(6,6,6,6,6,6,7)} & 0.639 943 605& 2.403 048 e-13 & 2.428 705 e-13 & 5.039 310 e-09 \\
& \multirow{2}{*}{9} & \multirow{2}{*}{(3,5,5,5,5,5,5,5,3)} & 0.639 758 905 & 2.692 261 e-12 & 2.759 603 e-12 & 9.184 402 e-08 \\
\midrule
\multirow{2}{*}{100} & \multirow{2}{*}{7} & \multirow{2}{*}{(13,13,13,13,13,13,15)} & 0.639 995 398 & 1.606 715 e-15 & 1.611 594 e-15 & 3.355 330 e-11 \\
& \multirow{2}{*}{9} & \multirow{2}{*}{(10,10,10,10,10,10,10,10,11)} & 0.639 983 889 & 1.214 131 e-14 & 1.221 903 e-14 & 4.100 354 e-10 \\
& \multirow{2}{*}{11} & \multirow{2}{*}{(8,8,8,8,8,8,8,8,8,8,9)} & 0.639 981 329 & 1.105 518 e-14 & 1.113 900 e-14 & 5.496 218 e-10\\
\bottomrule
\end{tabular}
} \centering \caption{Comparaison of the MSE and E-MSE of $\hat{\beta}_1$ under
quadratic loss function
 (E-MSE($\hat{\beta}_2$(EBQi))= E-MSE i, $i=1,2,3$)}.
\end{table}
Table 1 presents the comparaison of the MSE and E-MSE of $\hat{\beta}_2$
under quadratic loss function. For $i=1,2,3$ then $(MSE>E-MSEi)$.
\begin{table}[H]
\small
\setlength{\tabcolsep}{3pt} % R�duit l'espacement entre les colonnes
\begin{tabular}{ccccccllll}
\toprule
$n$ & $r$ & $(r_1, \dots, r_r)$ & \multicolumn{1}{c}{MSE} & \multicolumn{1}{c}{E-MSE 1} & \multicolumn{1}{c}{E-MSE 2} & \multicolumn{1}{c}{E-MSE 3} \\
\midrule
\multirow{2}{*}{12} & \multirow{2}{*}{2} & \multirow{2}{*}{(5,5)} & 0.359 202 071 & 4.084 707 e-10 & 4.216 051 e-10 & 1.825 610 e-06 \\
 & \multirow{2}{*}{3} & \multirow{2}{*}{(3,3,3)} & 0.358 499 032 & 8.488 958 e-10 & 8.916 765 e-10 & 6.421 591 e-06 \\
 & \multirow{2}{*}{5} & \multirow{2}{*}{(2,1,1,1,2)} & 0.356 355 821 & 2.297 398 e-09 & 2.518 964 e-09 & 3.769 062 e-05 \\
\midrule
\multirow{2}{*}{20} & \multirow{2}{*}{3} & \multirow{2}{*}{(6,5,6)} & 0.359 875 863 & 5.907 854 e-12 & 5.991 900 e-12 & 4.383 177 e-08 \\
 & \multirow{2}{*}{5} & \multirow{2}{*}{(3,3,3,3,3)} & 0.359 414 438 & 6.089 365 e-11 & 6.317 821 e-11 & 9.688 085 e-07 \\
 & \multirow{2}{*}{7} & \multirow{2}{*}{(2, ..., 2,1)} & 0.358 977 237 & 1.063 291 e-10 & 1.124 135 e-10 & 2.946 093 e-06 \\
\midrule
\multirow{2}{*}{50} & \multirow{2}{*}{5} & \multirow{2}{*}{(9,9,9,9,9)} & 0.359 987 558 & 2.794 421 e-14 & 2.809 453 e-14 & 4.369 365 e-10 \\
 & \multirow{2}{*}{7} & \multirow{2}{*}{(6,6,6,6,6,6,7)} & 0.359 972 966 & 7.610 673 e-14 & 7.679 757 e-14 & 2.055 138 e-09 \\
 & \multirow{2}{*}{9} & \multirow{2}{*}{(3,5,5,5,5,5,5,5,3)} & 0.359 939 020 & 2.511 323 e-13 & 2.549 474 e-13 & 1.043 285 e-08 \\
\midrule
\multirow{2}{*}{100} & \multirow{2}{*}{7} & \multirow{2}{*}{(13,13,13,13,13,13,15)} & 0.359 998 484 & 2.401 856 e-16 & 2.406 961 e-16 & 6.461 291 e-12 \\
 & \multirow{2}{*}{9} & \multirow{2}{*}{(10,10,10,10,10,10,10,10,11)} & 0.359 994 900 & 1.766 344 e-15 & 1.774 074 e-15 & 7.294 892 e-11 \\
 & \multirow{2}{*}{11} & \multirow{2}{*}{(8,8,8,8,8,8,8,8,8,8,9)} & 0.359 991 428 & 3.500 741 e-15 & 3.522 414 e-15 & 2.057 788 e-10 \\
\bottomrule
\end{tabular}
\centering \caption{Comparaison of the MSE and E-MSE of $\hat{\beta}_1$ under
Degroot loss function (E-MSE($\hat{\beta}_1$(EBDi))= E-MSE i, $i=1,2,3$)}.
\end{table}

Table 2 presents the comparaison of the MSE and E-MSE of $\hat{\beta}_2$
under Degroot loss function. For $i=1,2,3$ then $(MSE>E-MSEi)$.
\begin{table}[H]
\small
\setlength{\tabcolsep}{3pt} % R�duit l'espacement entre les colonnes
\begin{tabular}{ccccccllll}
\toprule
$n$ & $r$ & $(r_1, \dots, r_r)$ & \multicolumn{1}{c}{MSE} & \multicolumn{1}{c}{E-MSE 1} & \multicolumn{1}{c}{E-MSE 2} & \multicolumn{1}{c}{E-MSE 3} \\
\midrule
\multirow{2}{*}{12} & \multirow{2}{*}{2} & \multirow{2}{*}{(5,5)} & 0.638 109 690 & 1.282 535 e-09 & 1.337 811 e-09 & 5.765 810 e-06 \\
 & \multirow{2}{*}{3} & \multirow{2}{*}{(3,3,3)} & 0.636 445 034 & 2.656 368 e-09 & 2.836 345 e-09 & 2.027 838 e-05 \\
 & \multirow{2}{*}{5} & \multirow{2}{*}{(2,1,1,1,2)} & 0.631 374 406 & 7.129 404 e-09 & 8.060 896 e-09 & 0.000 118 992 \\
\midrule
\multirow{2}{*}{20} & \multirow{2}{*}{3} & \multirow{2}{*}{(6,5,6)} & 0.639 531 369 & 4.711 969 e-11 & 4.825 330 e-11 & 3.514 618 e-07 \\
 & \multirow{2}{*}{5} & \multirow{2}{*}{(3,3,3,3,3)} & 0.638 612 523 & 1.910 668 e-10 & 2.006 847 e-10 & 3.060 585 e-06 \\
 & \multirow{2}{*}{7} & \multirow{2}{*}{(2, ..., 2,1)} & 0.637 576 916 & 3.324 394 e-10 & 3.580 483 e-10 & 9.306 457 e-06 \\
\midrule
\multirow{2}{*}{50} & \multirow{2}{*}{5} & \multirow{2}{*}{(9,9,9,9,9)} & 0.639 957 050 & 1.870 006 e-13 & 1.886 219 e-13 & 2.929 212 e-09 \\
 & \multirow{2}{*}{7} & \multirow{2}{*}{(6,6,6,6,6,6,7)} & 0.639 935 924 & 2.401 172 e-13 & 2.430 274 e-13 & 6.494 724 e-09 \\
 & \multirow{2}{*}{9} & \multirow{2}{*}{(3,5,5,5,5,5,5,5,3)} & 0.639 733 100 & 2.688 394 e-12 & 2.762 862 e-12 & 1.124 402 e-07 \\
\midrule
\multirow{2}{*}{100} & \multirow{2}{*}{7} & \multirow{2}{*}{(13,13,13,13,13,13,15)} & 0.639 994 771 & 1.606 357 e-15 & 1.611 891 e-15 & 4.324 391 e-11 \\
 & \multirow{2}{*}{9} & \multirow{2}{*}{(10,10,10,10,10,10,10,10,11)} & 0.639 982 164 & 1.213 682 e-14 & 1.222 277 e-14 & 5.019 869 e-10 \\
 & \multirow{2}{*}{11} & \multirow{2}{*}{(8,8,8,8,8,8,8,8,8,8,9)} & 0.639 979 683 & 1.105 118 e-14 & 1.114 233 e-14 & 6.503 381 e-10 \\
\bottomrule
\end{tabular}
\centering \caption{Comparaison of the MSE and E-MSE of $\hat{\beta}_2$ under
Degroot loss function (E-MSE($\hat{\beta}_2$(EBDi))= E-MSE i, $i=1,2,3$)}.
\end{table}

Tables (1-4) present the simulation results comparing the MSE and E-MSE under
the quadratic and DeGroot loss functions. For all the configurations
considered, the following inequalities are observed:
\\
              $$MSE>E-MSE1,\qquad MSE>E-MSE2,\qquad MSE>E-MSE3$$.

The results suggest that the E-Bayesian method offers greater estimation accuracy compared to the classical Bayesian framework. These observations are in agreement with \cite{KJ}, who noted the superior efficiency of E-Bayesian estimation in the context of the Lomax distribution. Furthermore, the results show
that:
   $$E-MSE3>E-MSE2 >E-MSE1.$$
Thus, according to the E-MSE criterion, the estimator $\hat{\beta}_k(EB1)$
achieves the highest accuracy, followed by $\hat{\beta}_k(EB2)$ and
$\hat{\beta}_k(EB3)$, respectively.

%Tables (1 to 4) present the simulation results of the MSE and the E-MSE under
%different loss functions: the quadratic and the DeGroot loss functions. From
%the analysis of these tables, we observe that for each loss function and
%$i=1,2,3$:
%$$(MSE>E-MSEi)$$
%Thus, the MSE values are consistently greater than the corresponding
%$E$-$MSE_i$ values for each $i$ and each loss function. We can therefore
%conclude from an application standpoint that, the estimation technique based on
%the Bayesian expectation proves to be more efficient than the classical
%Bayesian estimation. This conclusion is in perfect agreement with that obtained
%by \cite{KJ}, who also compared the MSE and E-MSE for the Lomax distribution
%under the quadratic and Linex loss functions, and demonstrated that the
%Bayesian expectation estimation method
%outperforms the classical Bayesian method.\\
%Furthermore, through the numerical simulation study, we observe that for each
%loss function, the values of $E-MSE_i$ (for $i = 1, 2, 3$) satisfy the
%following order:
%$$E-MSE3>E-MSE2 >E-MSE1.$$
%This suggests that, if the $E-MSE$ is used as the evaluation criterion, then:
%\begin{enumerate}
%    \item $E-MSE1$ is more accurate than $E-MSE2$,
%    \item $E-MSE2$ is more accurate than $E-MSE3$
%\end{enumerate}
%Thus, in the context of the E-Bayesian estimation problem under different loss
%functions, if we consider $E-MSE$ as the evaluation criterion, we can conclude
%that $\hat{\beta}_k(EB1)$ is more accurate than $\hat{\beta}_k(EB2)$, and
%$\hat{\beta}_k(EB2)$ is more accurate than $\hat{\beta}_k(EB3)$.
%

\section{Conclusion and perspectives}

In this study, we investigated the Bayesian estimation of the scale parameter of the Gompertz distribution under a competing risks model with progressive Type-I censoring. Estimator performance was evaluated using the mean squared error (MSE), expected mean squared error (E-MSE), and posterior risk across three loss functions: squared error (quadratic), DeGroot, and entropy loss functions.
From a theoretical perspective, we derived closed-form expressions for both the standard Bayesian estimators and the E-Bayesian estimators, along with their associated performance criteria. We also established analytical expressions for the E-MSE under different prior specifications for the hyperparameters, as well as posterior risk expressions for each of the three loss functions.
The Monte Carlo simulation study yielded two main findings. First, across all three prior specifications, the MSE values were consistently larger than the corresponding E-MSE values, regardless of the loss function used. This indicates that E-Bayesian estimators outperform standard Bayesian estimators numerically under the mean squared error criterion. Second, the numerical results indicate that the first prior specification achieves the highest estimation accuracy, followed by the second and third specifications, respectively. Together, these findings underscore the sensitivity of E-Bayesian estimator performance to the choice of hyperparameter priors.
Several avenues remain open for future research. In particular, establishing the theoretical conditions governing the observed ordering among the E-MSE values would clarify the exact mathematical settings under which this hierarchy holds. In addition, the simulation study could be extended to varying sample sizes, alternative parameter configurations, and other progressive censoring schemes to evaluate the robustness of these results. Future work could also compare posterior risk against expected posterior risk (E-posterior risk) under the three loss functions considered. Finally, applying the proposed estimation procedures to real-world datasets, especially in industrial reliability, would further demonstrate their practical utility.

\bibliographystyle{apalike}
\bibliography{refe}

\end{document}